\documentclass[11pt,letterpaper]{article}
\usepackage[margin=1in]{geometry}
\usepackage[T1]{fontenc}
\usepackage{amsmath,amsthm,amssymb,mathtools}
\usepackage{lmodern}
\usepackage{microtype,booktabs,array,enumitem,xcolor}
\usepackage{tikz}
\usetikzlibrary{arrows.meta,calc,positioning}
\usepackage[font=small,labelfont=bf,labelsep=period]{caption}
\usepackage{algpseudocode,placeins,needspace}
\DeclareCaptionType{algorithm}[Algorithm][List of Algorithms]

\usepackage{titlesec}
\usepackage[backend=bibtex,style=alphabetic,sorting=nyt,giveninits=true,
  maxalphanames=4,minalphanames=3,maxbibnames=99,doi=false,url=false,isbn=false]{biblatex}
\DeclareFieldFormat[article,inproceedings]{title}{%
  \iffieldundef{doi}
    {\iffieldundef{url}{#1}{\href{\thefield{url}}{#1}}}
    {\href{https://doi.org/\thefield{doi}}{#1}}}
\AtBeginBibliography{\interlinepenalty=10000}
\usepackage{hyperref}
\usepackage{bookmark}
\usepackage[capitalise,noabbrev,nameinlink]{cleveref}
\definecolor{ink}{HTML}{142F4B}
\definecolor{rust}{HTML}{A54219}
\definecolor{sea}{HTML}{00655E}
\definecolor{steel}{HTML}{536679}
\definecolor{pale}{HTML}{F3F6F8}
\hypersetup{pdftitle={Smith Is PPA-Complete},pdfsubject={Total search problems and Hamiltonian cycles},colorlinks=true,linkcolor=blue!55!black,citecolor=blue!55!black,urlcolor=blue!55!black}
\titleformat{\paragraph}[runin]{\normalfont\bfseries}{}{0pt}{}[.]
\titlespacing*{\paragraph}{0pt}{1.55ex plus .4ex minus .25ex}{.55em}
\titlespacing*{\subsubsection}{0pt}{2.1ex plus .45ex minus .3ex}{.95ex}
\setlist{leftmargin=1.9em,itemsep=.22em,topsep=.38em,parsep=0pt}
\newtheorem{theorem}{Theorem}
\newtheorem{lemma}{Lemma}
\newtheorem{proposition}{Proposition}
\theoremstyle{definition}
\newtheorem{definition}{Definition}
\Crefname{definition}{Definition}{Definitions}
\Crefname{theorem}{Theorem}{Theorems}
\Crefname{lemma}{Lemma}{Lemmas}
\Crefname{proposition}{Proposition}{Propositions}
\Crefname{section}{Section}{Sections}
\Crefname{subsection}{Section}{Sections}
\Crefname{subsubsection}{Section}{Sections}
\Crefname{algorithm}{Algorithm}{Algorithms}
\Crefname{line}{Line}{Lines}
\Crefname{equation}{Equation}{Equations}
\makeatletter
\def\theHALG@line{\arabic{algorithm}.\arabic{ALG@line}}
\AddToHook{env/algorithmic/begin}{\def\@currentcounter{ALG@line}}
\Crefname{ALG@line}{Line}{Lines}
\makeatother
\algrenewcommand\algorithmicrequire{\textbf{Input}}
\newcommand{\SMITH}{\textnormal{\textsc{Smith}}}
\newcommand{\LEAF}{\textnormal{\textsc{Leaf}}}
\newcommand{\PPA}{\textup{PPA}}
\newcommand{\HC}{\mathcal H}
\newcommand{\Path}{\mathcal P}
\newcommand{\Sol}{\mathcal X}
\newcommand{\Cell}{\mathcal C}
\newcommand{\Env}{E^{(i)}}
\newcommand{\Gmark}{\mathsf G}
\newcommand{\Hmark}{\mathsf H}
\newcommand{\U}{\mathsf U}
\newcommand{\V}{\mathsf V}

\newcommand{\bitnor}{\mathrel{\downarrow}}
\newcommand{\switch}[1]{\ensuremath{[#1]}}
\tikzset{line/.style={draw=ink,line width=.85pt},route/.style={draw=rust,line width=1.15pt},outside/.style={draw=steel,dashed,line width=.8pt},port/.style={circle,draw=ink,fill=white,inner sep=.7pt,minimum size=4.3mm,font=\small},pin/.style={circle,fill=ink,inner sep=1.5pt},box/.style={rounded corners=2.5pt,draw=steel,fill=pale},dir/.style={-{Stealth[length=2mm,width=1.5mm]},shorten >=2mm}}
\title{\SMITH\ Is \PPA-Complete}
\author{Zhengyang Liu\thanks{Beijing Institute of Technology.}}
\date{}
\begin{document}
\maketitle
\begin{abstract}
Given one Hamiltonian cycle in a graph whose vertices all have odd degree, how hard is it to find another?
We prove that this problem, \SMITH, is \PPA-complete even when all but one vertex have degree three, answering a question of Papadimitriou (1994).
Our reduction takes a circuit describing a graph of maximum degree two with $k$ leaves and constructs an explicit graph with exactly $k^2$ Hamiltonian cycles, one for each ordered pair of leaves.
In an intermediate graph, exactly $k$ Hamiltonian paths start at a designated vertex and end at a vertex of degree two.
We force all $k$ paths to end at the same vertex, so every Hamiltonian cycle in the final graph uses the same two edges at the exceptional vertex.
\end{abstract}

\section{Introduction}\label{sec:intro}

Fix an edge of a Hamiltonian cycle in a cubic graph.
Smith's theorem, recorded by Tutte~\cite{Tutte46}, guarantees a second Hamiltonian cycle through that edge.
In fact, every edge lies on an even number of Hamiltonian cycles.
Thomason~\cite{Thomason78} extended this parity theorem to all graphs in which every vertex has odd degree.

Thomason's proof suggests an algorithm.
In a cubic graph, open the given cycle into a path starting with the chosen edge and follow a sequence of path rotations until the path closes again.
This walk can take exponentially many steps~\cite{Kraw99,Cam01}.
Could a different algorithm find a second cycle efficiently, perhaps by abandoning the chosen edge?

\subsection{Our Result}

Papadimitriou~\cite{Pap94} formulated this search problem for graphs in which every vertex has odd degree and named it \SMITH.
He placed it in \PPA, the class of total search problems reducible to the undirected parity argument, and asked whether it is complete for this class.
We answer his question affirmatively.

\begin{theorem}\label{thm:main}
The search problem \SMITH\ is \PPA-complete, even on graphs in which all but one vertex have degree three.
\end{theorem}

The canonical problem for \PPA\ is \LEAF.
A circuit with $n$ input bits describes a graph of maximum degree two on $2^n$ vertices.
The vertex $0^n$ is promised to be a leaf. We must find another leaf.
Our reduction encodes the entire leaf set $S$ in an explicit graph $G$ with a given Hamiltonian cycle $C^\star$.
Writing $\HC(G)$ for the set of Hamiltonian cycles of $G$, we obtain a bijection
\begin{equation}\label{eq:main}
    \HC(G)\ \longleftrightarrow\ S\times S,
    \qquad C^\star\longleftrightarrow (0^n,0^n).
\end{equation}
Both directions are computable in polynomial time.
Thus $G$ has exactly $|S|^2$ Hamiltonian cycles, and every cycle other than $C^\star$ reveals a leaf different from $0^n$.
The result also holds when the second cycle must contain a specified edge of $C^\star$ (\Cref{sec:paths}).

\paragraph{Why the Endpoint Matters}
The two coordinates in \Cref{eq:main} come from two copies of a graph with degrees two and three.
We join their designated starts by an edge and connect every remaining degree-two vertex to a new vertex $t$.
Subdividing one edge in one copy before this operation makes the degree of $t$ odd.
Removing $t$ from any Hamiltonian cycle leaves a spanning path that must cross the edge between the copies.
Cutting that edge gives a Hamiltonian path in each copy, from its start to some degree-two vertex.

Suppose we construct exactly one path per leaf to a designated end.
If a path from the start can also end at another degree-two vertex, we could pair it with the given path in the other copy and obtain a second cycle without learning a new leaf.
We therefore force a unique endpoint in each copy.

\subsection{Proof Overview}\label{sec:overview}

We first encode leaves by a parity test, then realize that test by paths.
To rule out unintended endpoints, we exploit a second property of the encoding.

\paragraph{A Test That Ignores Its Own Bit}
Give each vertex of the input graph a binary name and route each edge between its two names on a Boolean cube.
Take the symmetric difference of the routes.
Every internal visit contributes twice to the degree, so the vertices of odd degree are exactly the names of the leaves.

For a cube vertex $x$, let $b_i$ indicate whether the incident edge in direction $i$ survives.
The sum of these bits is odd exactly when $x$ names a leaf.
Flipping $x_i$ moves to the other endpoint of the same edge, so $b_i$ is independent of $x_i$.
We choose the routes so that each $b_i$ has a polynomial-size formula that never reads $x_i$ (\Cref{lem:cube}).

\paragraph{One Row, Two Tests}
Arrange the formulas in a row, one per \emph{cell}.
Run two tracks through the row, interchanging them at each cell whose formula evaluates to one.
Join the lower ends of the tracks.
An odd number of interchanges gives a single path between the upper ends.
An even number leaves a separate cycle through the lower ends.

A \emph{block} for $x_i$ makes a single choice for all occurrences of that variable.
A chain of edges connects the blocks to the row.
On the intended path the chain lets both tracks pass through every cell.
An unintended endpoint either leaves a separate cycle or forces a shift in the selected chain edges at some block $i$.
We study this shift by temporarily connecting the start to block $i$.
The tracks now double back on either side of cell $i$, so the wiring forms a single cycle exactly when $b_i=1$ (\Cref{lem:test}).

\paragraph{Why Intermediate Steps Matter}
Block $i$ implements a sequence of local changes that takes every reading of $x_i$ from zero to one.
With the temporary connection in place, the single-cycle test gives the same answer at both extremes because $b_i$ ignores $x_i$.
An omitted connection, or \emph{gap}, can expose an intermediate state in which different occurrences of $x_i$ disagree.
The independence of $b_i$ from $x_i$ alone says nothing about such a state.
We therefore choose the changes so that the single-cycle test gives the same answer after \emph{every} step.

\begin{figure}[htbp]
\centering
\begin{tikzpicture}[x=1cm,y=1cm,font=\small]
\foreach \dx/\k/\txt in {0/0/Before a change,4.65/1/After the change,9.3/2/Closing at the gap}{
\begin{scope}[shift={(\dx,0)}]
\draw[outside] (0,1.13) to[out=165,in=195] (0,0);
\draw[outside] (2.2,1.13) to[out=15,in=-15] (2.2,0);
\ifcase\k
\draw[route] (0,1.13)--(2.2,1.13) (0,0)--(2.2,0);
\or
\draw[route] (0,1.13)--(2.2,0) (0,0)--(2.2,1.13);
\or
\draw[route] (0,1.13) to[out=0,in=0] (0,0) (2.2,1.13) to[out=180,in=180] (2.2,0);
\fi
\foreach \xn/\yn/\t in {0/1.13/p,2.2/1.13/a,0/0/b,2.2/0/c}{\node[port] at (\xn,\yn){$\t$};}
\node[below] at (1.1,-.28){\txt};
\end{scope}}
\end{tikzpicture}
\caption{Three ways to reconnect four ends.
The dashed paths stay fixed.
Here the first two pairings each give one cycle, so the pairing forced by a gap gives two.}\label{fig:four}
\end{figure}
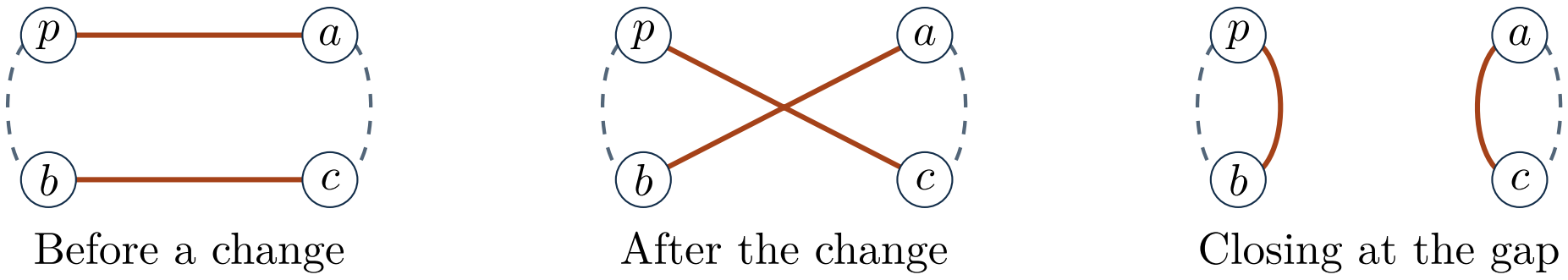

To see why this suffices for an ordinary change, cut two edges in a collection of disjoint cycles.
There are three ways to pair the four ends (\Cref{fig:four}).
If an untouched cycle remains, none gives a single cycle.
Otherwise two paths remain, and exactly two pairings join them into one cycle.

The first two pairings describe the states before and after a change.
Suppose the path omits the half of a subdivided wire incident to an ordinary step.
The subdivision vertex then has path degree one and must be the endpoint opposite the start.
Joining it to the start gives the third pairing on the same four ends, with the same paths outside the step.
Since the first two pairings agree on whether there is a single cycle, the third cannot give one.
This contradicts the fact that closing a Hamiltonian path gives one cycle.

\paragraph{Choosing the Changes Without Knowing the Bits}
We arrange the other cells so that each is traversed in a fixed direction for either value.
We can then undo their gates, change the exposed readings of $x_i$, and reverse the opening sequence.
The return trip is the opening sequence for the new assignment run backward.
Fixing the pivot in one configuration on eight ends leaves only one ordinary change that works for both cell values.
The only common next move on those ends with that pivot undoes the change.
We use a seven-cycle to change three pairs at once and check its five possible gaps directly.

\section{Preliminaries}\label{sec:prelim}

\subsection{The Search Problems}\label{sec:reductions}

All graphs are finite, simple, and undirected.
A Hamiltonian cycle visits every vertex exactly once.
We identify cycles by their edge sets.
We first state the search problem for explicit graphs.

\begin{definition}[\SMITH]\label{def:smith}
Given a graph $G$ in which every vertex has odd degree and a Hamiltonian cycle $C^\star$ of $G$, find a Hamiltonian cycle $C\ne C^\star$ of $G$.
\end{definition}

Our source problem describes a graph of maximum degree two by its local adjacency rule.

\begin{definition}[\LEAF]
A Boolean circuit lists at most two neighbors of each $v\in\{0,1\}^n$.
We discard loops and duplicate entries and keep an edge only if its endpoints list each other.
The input is the circuit, with the promise that $0^n$ has degree one.
Find a vertex $v\ne 0^n$ of degree one.
\end{definition}

Thomason's theorem~\cite{Thomason78} guarantees a solution to \SMITH.
The handshaking lemma guarantees one for \LEAF, since the odd-degree vertices are exactly the leaves.
A polynomial-time reduction constructs a target instance and converts any solution back to a source solution, both in polynomial time.
The class \PPA\ (Polynomial Parity Argument) consists of the search problems that reduce to \LEAF~\cite{Pap94,FG19}.

\subsection{Encoding Leaves on a Boolean Cube}\label{sec:cube}

To keep test $i$ fixed as we change $x_i$, we require its formula to omit $x_i$ entirely.
For $x\in\{0,1\}^d$ let $x_{-i}$ denote the string obtained by deleting bit $i$, and let $\oplus$ denote addition modulo two.
We use formulas with variables at the leaves and binary NOR gates $a\bitnor b=\neg(a\lor b)$ at the internal nodes.

\begin{lemma}[Encoding the Leaves]\label{lem:cube}
Given a \LEAF\ instance, we can construct in polynomial time $d\ge 2$ formulas $b_i$, each omitting $x_i$.
There are polynomial-time maps in both directions realizing a bijection between the leaf set $S$ and
\[
       \Sol=\Bigl\{x\in\{0,1\}^d \,\Bigm|\, \bigoplus_{i=1}^d b_i(x_{-i})=1\Bigr\}.
\]
\end{lemma}

\begin{proof}
The difficulty is to test membership in a route by a small formula even when the neighbor circuit has large depth.
We include its computation in each vertex name, so the formula need only check local consistency.

Use a bounded fan-in circuit that also removes loops and duplicates and checks reciprocity with one extra circuit copy per proposed neighbor.
Let $R(v)$ consist of $v$ followed by the gate values in topological order, and write $M$ for its length.
The record has polynomial length, with $M\ge n\ge 1$ since the instance has a leaf.
Each input has a unique valid record, and all gate equations can be checked in parallel.

Use a cube of dimension $d=3M$ and write its vertices in two fields $(A,B)$ of lengths $M$ and $2M$.
The name of $v$ is $(R(v),0)$, where $0$ denotes a field of zeros of the appropriate length.
For an edge $e=\{v,w\}$ let $B_e$ be the two records in increasing order of their inputs.
For each incidence $(v,e)$, take the following route, changing bits from left to right in each field and skipping bits that need no change.
\[
      (R(v),0)\ \longrightarrow\ (R(v),B_e)\ \longrightarrow\ (0,B_e).
\]
Take the symmetric difference of the edge sets of these routes.
All internal contributions to the degree of a vertex cancel modulo two.
The two incidences of $e$ contribute the same end $(0,B_e)$ twice.
The remaining ends are exactly the names of the odd-degree vertices, which are the leaves.
The unique edge in direction $i$ at $x$ is specified by $x_{-i}$, the bits common to its endpoints.
Let $b_i(x_{-i})$ indicate whether it survives.
The XOR of these indicators is the degree of $x$ modulo two.
This proves the asserted correspondence, with inverse given by reading the first $n$ bits.

To construct $b_i$, fix a cube edge by specifying all coordinates except $i$.
The unchanged field identifies at most two candidate incidences.
When writing $B$, we know the vertex from $A$ and can try each of its at most two neighbors.
When erasing $A$, we know the edge from $B$ and can try its two endpoints.
We test each candidate and take the parity of the answers.

\begin{itemize}
\item \emph{Writing $B$.}
If the missing coordinate is position $j$ of $B$, validate $A=R(v)$ and try each neighbor of $v$ listed in the record.
For a candidate edge $e$, the visible prefix of $B$ must agree with $B_e$, the missing bit of $B_e$ must be one, and the visible suffix must be zero.
The two inputs are available in $A$ and its confirmed neighbor list, so their order is known even if the visible prefix stops inside the first input.
Append a one to the visible prefix of $B$ and check each of its first $j$ entries against the corresponding input bit or gate equation.
Each gate test reads its predecessors directly from the supplied prefix of its record.
By induction in topological order these checks hold exactly when the augmented prefix equals the first $j$ bits of $B_e$.

\item \emph{Erasing $A$.}
Validate $B$ as the ordered records of two adjacent vertices.
For each of the two records, check that its bit at the missing position $j$ is one, that $A$ is zero before $j$, and that $A$ agrees with the record after $j$.
\end{itemize}

All checks are local gate tests, equality tests, or comparisons, combined by balanced Boolean operations.
They have bounded fan-in depth $O(\log M)$, even after conversion to binary NOR gates.
Expanding from the output gives a formula of size $2^{O(\log M)}=M^{O(1)}$ using only $x_{-i}$.
For constants, choose any variable $y$ other than $x_i$ and use $y\bitnor(y\bitnor y)=0$ and $0\bitnor 0=1$.
\end{proof}

\subsection{Paths and Pairings}\label{sec:prefix}

Our intermediate graph $D$ has degrees two and three and a specified degree-two vertex $s$.
A Hamiltonian path in $D$ is \emph{admissible} if it starts at $s$ and ends at another degree-two vertex.
Write $\Path(D,s)$ for the set of such paths.

\paragraph{Pairings}
Represent each path in a collection of vertex-disjoint paths by the unordered pair $ab$ of its ends, so $ab=ba$.
Record any separate cycles as well.
We write $\uplus$ for union with multiplicities, under which two copies of one pair form a cycle.
Fix a collection of paths and cycles, called the \emph{exterior}.
For a pairing $M$ of the free ends, let $\chi(M)$ indicate whether adding $M$ gives a single cycle.
On four distinct ends $p,a,b,c$, the observation in \Cref{fig:four} gives
\begin{equation}\label{eq:four}
   \chi(pb,ac)=\chi(pa,bc)\oplus\chi(pc,ab).
\end{equation}
Any pairs common to the three completions are included in the exterior.

\paragraph{Ordinary Changes}
Fix an end $p$, called the \emph{pivot}.
An ordinary change with target $c$, denoted by $\switch{c}$, replaces $pa,bc$ by $pc,ab$.
The target specifies the new partner of $p$.
Targeting its old partner $a$ undoes the change.

\paragraph{Traversal Words}
Suppose the current pairing and the exterior form a single cycle.
Mark the pairs under consideration, including the pair at $p$.
Starting at $p$ along that pair, list the ends of the marked pairs in traversal order.
In this \emph{traversal word}, positions $0,1$ form a pair, as do $2,3$ and so on.
The paths between successive pairs, including the return to $p$, stay fixed during the change.

For example, $pa\,|\,cb$ records pairs $pa,cb$ and fixed paths $ac,bp$.
We usually omit the bars.
A target specifies an end by name, while its position in the current word determines the effect of the change.

\begin{lemma}[Prefix Reversal]\label{lem:flip}
If $c$ occurs at a positive even position $j$, the instruction $\switch{c}$ preserves the cycle and reverses positions $1$ through $j$ of its traversal word.
At an odd position $j>1$ it produces two cycles.
\end{lemma}

\begin{proof}
Cut $pa$ and $bc$.
For even $j$ the cyclic order was $pa\cdots cb\cdots p$.
The remaining paths are $ac,bp$.
Adding $pc,ab$ rejoins them, traversing the segment from $a$ to $c$ backward.
For odd $j$ the order was $pa\cdots bc\cdots p$.
The same joins now close the two paths separately.
\end{proof}

Thus we can check a proposed list of targets by reversing prefixes.
When several traversal words are possible, the same target must occur at a positive even position in each word, but the positions may differ.

In a local calculation we use $0$ for $p$ and $1$ for its partner on entry.
The path from $1$ to the first marked end may contain the entire preceding part of the construction.
A final word beginning with $01$ and entering this path in its original direction restores that prefix.

\section{Construction}\label{sec:construction}

Papadimitriou~\cite{Pap94} proved membership in \PPA.
For hardness, apply \Cref{lem:cube} to a \LEAF\ instance.
To encode the starting leaf $0^n$, evaluate the circuit used in the lemma on $0^n$ and set
$x^\star=(R(0^n),0^{2M})\in\Sol$.
The gate values in $R(0^n)$ need not all be zero.
Let $N\ge d$ count all nodes in the $d$ formula trees.
We first realize $\Sol$ by admissible paths in $D$, then join two copies to form $G$.
Subdividing $h_0h_1$ in one copy makes the degree of the new vertex $t$ odd without changing the admissible paths.

\begin{proposition}\label{prop:realize}
In polynomial time we can construct a graph $D$ on $O(dN)$ vertices of degrees two and three, with distinct degree-two vertices $s,z,h_0,h_1$ and an edge $h_0h_1$.
Every admissible path from $s$ ends at $z$, and $\Path(D,s)$ is in bijection with $\Sol$.
Both maps are computable in polynomial time.
\end{proposition}

Reading the reduction from a cycle back to the input gives the following sequence of bijections.
\[
 \HC(G) \ \longleftrightarrow\ \Path(D,s)\times\Path(D,s)
        \ \longleftrightarrow\ \Sol\times\Sol
        \ \longleftrightarrow\ S\times S .
\]
The first arrow splits the cycle, the second reads the bits, and the third recovers the leaves by \Cref{lem:cube}.
We prove the first two bijections in \Cref{sec:correctness}.

\subsection{Formula Cells}\label{sec:formula}

Cell $i$ computes $b_i$ using two copies of its formula tree.
Each occurrence of $x_j$ in either copy contributes six ends, which block $j$ pairs according to a single choice of $x_j$ across the row.
In particular, block $i$ controls readings in other cells only, since $b_i$ omits $x_i$.
We first derive the required cell pairings and then show how to realize them from the variable occurrences.

\begin{figure}[htbp]
\centering
\begin{tikzpicture}[x=.91cm,y=.81cm,font=\small]
\foreach \dx/\val in {0/0,8/1}{
\begin{scope}[shift={(\dx,0)}]
\draw[box] (0,0) rectangle (5.9,2.46);
\coordinate (v0) at (0,2.12);\coordinate (v1) at (0,1.08);
\coordinate (v2) at (5.9,2.12);\coordinate (v3) at (5.9,1.08);
\coordinate (v4) at (1.75,0);\coordinate (v5) at (4.15,0);
\ifnum\val=0
\draw[outside] (v2)--(v4);
\draw[line,dir] (v3)--node[pos=.78,below,fill=pale,inner sep=1pt] {$\Hmark$}(v1);
\draw[route,dir] (v5)--node[pos=.71,fill=pale,inner sep=1pt] {$\Gmark$}(v0);
\else
\draw[outside] (v1)--(v2);
\draw[line,dir] (v0)--node[pos=.76,right,fill=pale,inner sep=1pt] {$\Hmark$}(v4);
\draw[route,dir] (v3)--node[midway,above left,inner sep=1pt] {$\Gmark$}(v5);
\fi
\foreach \j in {0,...,5}{\node[port] at (v\j) {$\j$};}
\node[above] at (2.95,2.46) {$\Cell_{\val}$};
\end{scope}}
\end{tikzpicture}
\caption{The two possible path systems of one cell.
In $\Cell_0$ the paths are $05,13,24$, and in $\Cell_1$ they are $04,12,35$.
An arrow specifies the direction of the mark on that path.
Crossings are not vertices.}\label{fig:cells}
\end{figure}
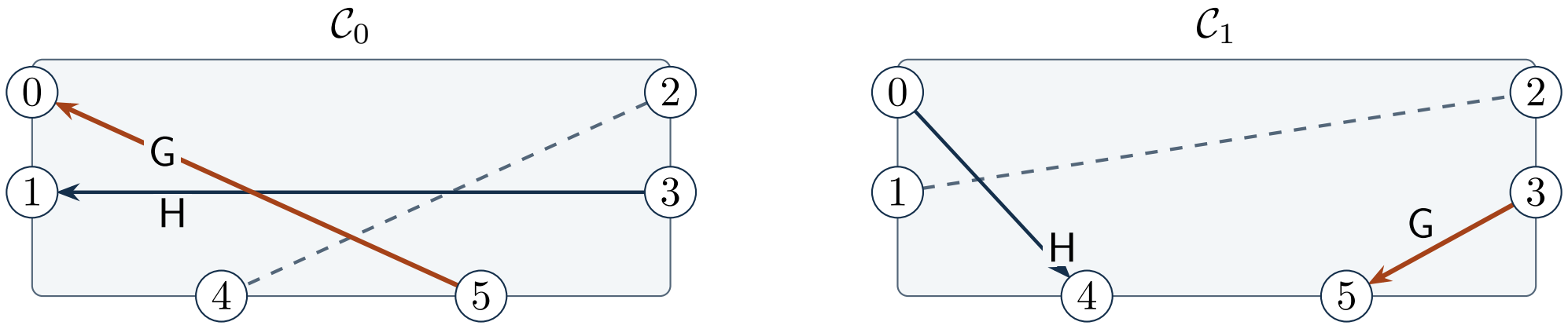

\paragraph{Deriving the Cell Pairings}
In \Cref{fig:cells}, ends $0,1$ face left, $2,3$ face right, and $4,5$ connect to the chain.
Joining $4$ to $5$ should give the two tracks $02,13$ for value zero and the crossed tracks $03,12$ for value one.
Joining $2$ to $5$ should instead give $04,13$ for either value, so that a suffix of the row can fold back independently of its values.
Neither join may create a separate cycle.

These requirements determine both pairings.
Each join leaves one original pair intact.
At value zero, if $13$ were absent, both $02$ and $04$ would have to be present, which is impossible.
With $13$ present, excluding $45$ and $25$ leaves only $05,24$.
At value one, the surviving pair from $\{03,12\}$ and the surviving pair from $\{04,13\}$ must be disjoint.
Only $12$ and $04$ qualify, leaving $35$.
In both cases, adding $03$ after $25$ joins $04$ to $31$.
Thus we can open the gates from $4$ to $1$ for either cell value.

\paragraph{Encoding a Subtree}
We use two copies of the formula so that the output gate receives equal inputs and need only realize the two pairings just derived.
Build both trees from the leaves up.
Each subtree has a head $\ell$, a tail $r$, and two directed marks $A=(a,a')$ and $B=(b,b')$.
Inserting the marks as temporary pairs gives a path from $\ell$ to $r$.
It traverses $[A,B]$ for zero and $[B,-A]$ for one, where $-A$ runs from $a'$ to $a$.

\paragraph{Variable Readings}
At a leaf labeled $x_j$, deleting the marks leaves three pairs.
We call this six-end system a \emph{reading} of $x_j$.
\[
\begin{array}{c|ccc}
x_j=0 & \ell a & a'b & b'r\\
x_j=1 & \ell b & b'a' & ar
\end{array}
\]
Use six fresh ends per occurrence and assign all six to block $j$.

\paragraph{NOR Gates}
Gate labels are local and independent of cell labels.
Within each gate, $a,b,c,d$ stand for $10,11,12,13$.
Label the left child's marks $A,B$ by $23,45$ and the right child's by $67,89$, in their forward directions.
Join the left tail to the right head.
Keep the left head, label the right tail $a$, and connect a fresh end $b$ to a new tail.
Remove the children's marks and use
\[
   \text{fixed pairs }29,48,3b,\qquad
   \text{new marks } A=(7,6),\quad B=(a,5).
\]

\paragraph{Output Gate}
Join the two copies of $b_i$ as follows.
Label the first copy's marks $23,45$ and the second copy's marks $89,ab$, in their forward directions.
Label the first tail $6$, the second head $7$ and the second tail $c$.
Keep the first head and connect a fresh end $d$ to a new tail.
Remove the four marks and install the four fixed pairs
\[
    24,\qquad 5d,\qquad \Gmark=(c,9),\qquad \Hmark=(7,6).
\]
We use $\Gmark$ to enter the row and $\Hmark$ to implement a three-pair change.
Their orders fix the reference directions.
Relabel the six free ends as follows.
\[
\begin{array}{c|cccccc}
  \text{Cell end}&0&1&2&3&4&5\\ \hline
  \text{Gate end}&a&\text{new tail}&3&8&\text{left head}&b
\end{array}
\]

For $\beta_i=b_i(x_{-i})$ the cell realizes $\Cell_{\beta_i}$ in \Cref{fig:cells}.
\Cref{lem:cell} verifies these pairings and shows how to undo the gates once $25,03$ are in place.

\subsection{Variable Blocks}\label{sec:steps}

Block $i$ must make one choice for all readings of $x_i$.
Its two states are the extremes of a list of $m$ changes.
A missing connection can expose an intermediate state, so the order of the changes matters.

For now take the list as given.
\Cref{sec:protect} constructs the list once the cells are connected.
Write $p=p_i$ for the pivot and $q=q_i$ for its initial partner.
Initially all readings of $x_i$ are zero.
The remaining ends form auxiliary \emph{work pairs}, including $pq$.
The list sets all readings to one and restores the work pairs.

A \emph{port} is a vertex awaiting a connection to another port.
We call this connection a \emph{wire}.
A path has a \emph{gap} at a port if it omits the incident edge of its wire.
Create a vertex for $p$ and vertices $v_0,\ldots,v_m$.
Put step $j$ between $v_{j-1}$ and $v_j$.
Its edges to these vertices are the \emph{left} and \emph{right attachments}, respectively.
Choosing left through step $j$ and right thereafter leaves only $v_j$ unattached.
A temporary edge $pv_j$ then represents the pairing after $j$ changes, including the initial pairing when $j=0$.

An end name follows the path as we extend it.
Initially $v_0$ carries the name $q$, so $pv_0$ represents $pq$.
For every other initial pair, join two temporary vertices carrying its end names.
When extending an end $b$, call its current vertex the \emph{old $b$} and move the name to the new endpoint.
Only the last vertex carrying $b$ receives its outside connection.

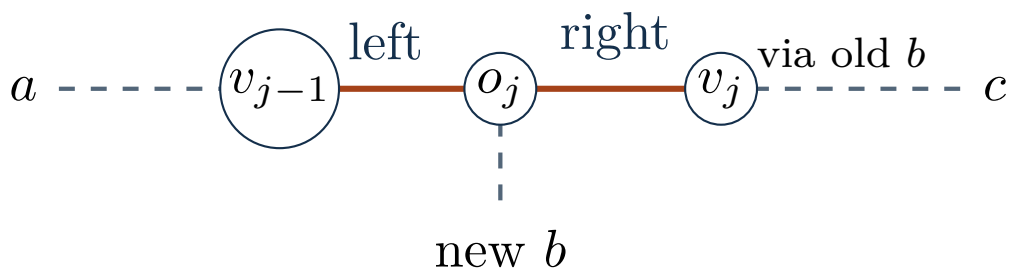
\begin{figure}[htbp]
\centering
\begin{minipage}[c]{.43\linewidth}
\centering
\begin{tikzpicture}[x=1cm,y=1cm,font=\small]
\draw[outside] (-2.92,0) node[left] {$a$} -- (-1.46,0)
  (1.46,0) -- node[above,font=\scriptsize] {via old $b$} (3.05,0) node[right] {$c$}
  (0,0)--(0,-.79) node[below] {new $b$};
\draw[route] (-1.46,0)--(0,0)--(1.46,0);
\foreach \x/\txt in {-1.46/{v_{j-1}},0/{o_j},1.46/{v_j}}{
\node[port] at (\x,0) {$\txt$};}
\node[above,ink] at (-.76,.06) {left};
\node[above,ink] at (.76,.06) {right};
\end{tikzpicture}
\end{minipage}\hfill
\begin{minipage}[c]{.55\linewidth}
\centering\small
\begin{tabular}{@{}lccc@{}}
\toprule
 & Selected & $p$ joins & Pairs\\
\midrule
Before & Right & $v_{j-1}$ & $pa,bc$\\
After & Left & $v_j$ & $pc,ab$\\
Gap at $o_j$ & Both & new $b$ & $pb,ac$\\
\bottomrule
\end{tabular}
\end{minipage}
\caption{One ordinary change realizes the three pairings in \Cref{fig:four}.
Dashed paths lead to the named ends.
In the last row closing the path joins $p$ to the exterior end of the missing wire.}\label{fig:step}
\end{figure}

\paragraph{Ordinary Changes}
Consider $pa,bc\longrightarrow pc,ab$.
At entry $v_{j-1}$ leads to $a$ and the old $b$ leads to $c$.
Put a vertex $o_j$ between $v_{j-1}$ and $v_j$, run a fixed wire from $v_j$ to the old $b$, and move the name $b$ to $o_j$.
The right attachment keeps $b$ paired with $c$.
The left attachment pairs $b$ with $a$ and leaves $v_j$ leading to $c$ (\Cref{fig:step}).

\FloatBarrier
\paragraph{Three-Pair Changes}
When two cell values require incompatible ordinary changes, we reconnect three pairs at once (\Cref{lem:order}).
Label the six ends $0,\ldots,5$, with pivot $0=p$.
A forward step replaces $01,23,45$ by $05,12,34$ and an inverse step reverses this change.
The five-cycle $1,2,4,5,3$ realizes both states, but a gap at $4$ can close into a single cycle (\Cref{sec:exclude}).
The offending closure uses $24$, an edge that neither normal state needs.

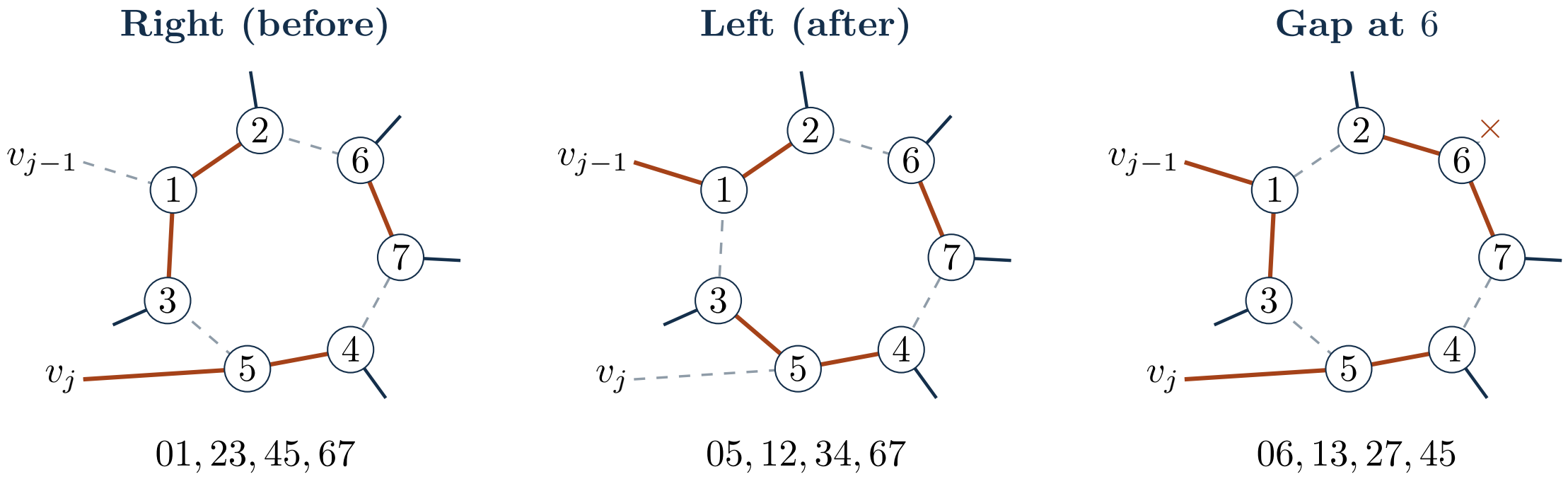
\begin{figure}[htbp]
\centering
\begin{tikzpicture}[x=1cm,y=1cm,font=\small]
\foreach \shiftx/\state/\titletext/\pairs in {
  0/0/{Right (before)}/{01,23,45,67},
  5.15/1/{Left (after)}/{05,12,34,67},
  10.30/2/{Gap at $6$}/{06,13,27,45}}{
\begin{scope}[shift={(\shiftx,0)}]
\foreach \j/\ang in {1/150,2/99,6/48,7/-3,4/-54,5/-105,3/-156}{
  \coordinate (c\j) at (\ang:1.14);
  \coordinate (d\j) at (\ang:1.70);}
\coordinate (l) at (-1.83,.83);
\coordinate (r) at (-1.83,-1.20);
\node[ink] at (-.22,2.10) {\textbf{\titletext}};
\draw[draw=steel!65,dashed,line width=.65pt] (c1)--(c2)--(c6)--(c7)--(c4)--(c5)--(c3)--cycle
    (l)--(c1) (r)--(c5) (c6)--(d6);
\foreach \j in {2,3,4,7}{\draw[line] (c\j)--(d\j);}
\ifnum\state<2 \draw[line] (c6)--(d6);\fi
\ifcase\state
  \draw[route] (c2)--(c1)--(c3) (c4)--(c5)--(r) (c6)--(c7);
\or
  \draw[route] (l)--(c1)--(c2) (c3)--(c5)--(c4) (c6)--(c7);
\or
  \draw[route] (l)--(c1)--(c3) (c2)--(c6)--(c7) (c4)--(c5)--(r);
  \node[text=rust,fill=white,inner sep=.1pt] at ($(c6)!.71!(d6)$) {$\times$};
\fi
\node[left,inner sep=1pt] at (l) {$v_{j-1}$};
\node[left,inner sep=1pt] at (r) {$v_j$};
\foreach \j in {1,...,7}{\node[port] at (c\j) {$\j$};}
\node at (-.22,-1.93) {$\pairs$};
\end{scope}}
\end{tikzpicture}
\caption{A forward step on the seven-cycle.
Both normal choices use $67$ and preserve the marked path.
The pivot $0$ lies outside the cycle.
It contributes a temporary pair in the first two panels and the closing pair $06$ in the third.
Solid edges are selected, and the cross marks the missing wire half.}\label{fig:seven}
\end{figure}

Replace its edge $24$ by $2$--$6$--$7$--$4$, giving the cycle $1,2,6,7,4,5,3$ in \Cref{fig:seven}.
The pivot stays outside.
Cut the mark $\Hmark$ of the cell being rearranged.
In both directions of the change, connect its two sides to $6,7$ in the reference order of $\Hmark$.
Both normal choices use $67$, so the marked path stays intact.
Reversing the step exchanges the attachments at $1,5$ but keeps the two sides of the mark in the same order, allowing the same gap analysis in both directions.
Use the following attachments and wires.
\[
\begin{array}{c|cccc}
  &\text{left at } v_{j-1}&\text{right at }v_j
  &\text{wire from }3&\text{wire from }v_j\\ \hline
 \text{Forward}&1&5&\text{old }2&\text{old }4\\
 \text{Inverse}&5&1&\text{old }4&\text{old }2
\end{array}
\]
Move the names $2,4$ to the corresponding cycle vertices.
For example, in the forward step vertex $3$ reaches end $3$ via the old $2$ since the incoming pairing contains $23$.

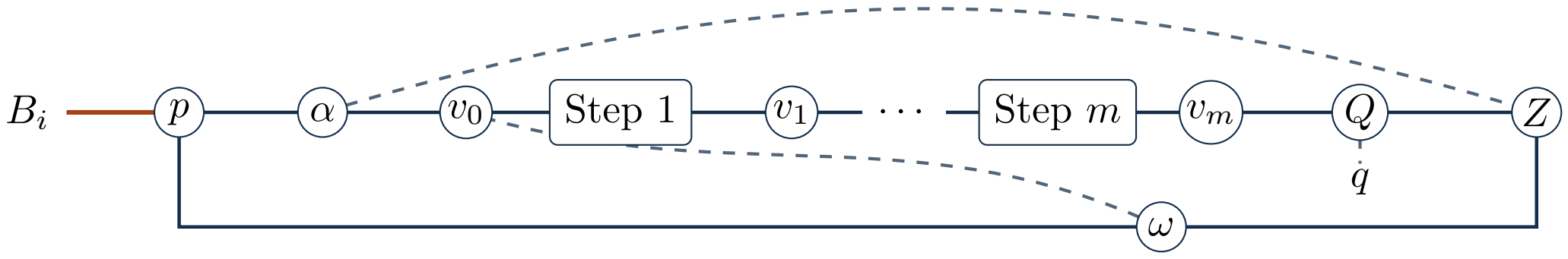
\begin{figure}[htbp]
\centering
\begin{tikzpicture}[x=.96cm,y=.95cm,font=\small]
\draw[line] (0,0)--(12.3,0)--(12.3,-1.05)--(0,-1.05)--cycle;
\draw[outside] (1.3,0) to[out=17,in=163] (12.3,0);
\draw[outside] (8.9,-1.05) to[out=155,in=-17] (2.6,0);
\draw[outside] (10.7,0)--(10.7,-.47) node[below,inner sep=1pt]{$q$};
\draw[route] (0,0)--(-1.02,0)node[left]{$B_i$};
\foreach \x/\k in {0/p,1.3/\alpha,2.6/v_0,5.55/v_1,9.35/v_m,10.7/Q,12.3/Z}
{\node[port] at (\x,0) {$\k$};}
\node[fill=white,draw=ink,rounded corners=2pt] at (4,0) {Step $1$};
\node[fill=white] at (6.57,0) {$\cdots$};
\node[fill=white,draw=ink,rounded corners=2pt] at (7.96,0) {Step $m$};
\node[port] at (8.9,-1.05) {$\omega$};
\end{tikzpicture}
\caption{Closing a variable block.
The two dashed arcs are fixed wires.
The wires extending individual ends at the steps are omitted.
The choice at $p$ determines all the steps when the block is complete.}\label{fig:block}
\end{figure}

\paragraph{Closing the Block}
The closing path forces all steps of an intact block to choose the same side (\Cref{lem:whole}).
In our lists $q$ stays at $v_0$ and is again paired with $p$ at the end.
Remove the temporary pivot edge.
Introduce $\alpha,\omega,Q,Z$ and add the path $v_m,Q,Z,\omega,p,\alpha,v_0$ and the wires $\alpha Z,\omega v_0$ (\Cref{fig:block}).
Move the name $q$ to $Q$ and reserve the wire at $p$ for a vertex $B_i$ of the chain below.
The two choices encode the bit as follows.
\begin{equation}\label{eq:choice}
\begin{array}{c|l|l}
   &\text{edges on the closing path}&\text{attachments at all steps}\\ \hline
   x_i=0 &p\omega,\ \alpha v_0,\ QZ &\text{right}\\
   x_i=1 &p\alpha,\ \omega Z,\ v_mQ &\text{left}
\end{array}
\end{equation}
In each seven-cycle take both cycle edges at the unused attachment and pair the remaining four vertices consecutively.

The ports are $p,\alpha,\omega,Q,Z$, all $v_j$, each ordinary vertex $o_j$ and vertices $2,3,4,6,7$ of each seven-cycle.
A block is \emph{complete} if none of its ports has a gap.
For a subdivided wire, only the half incident to the port in question matters.

\subsection{Connecting the Cells and Blocks}\label{sec:chain}

We now connect the cells to the chain through the pair $p_iq_i$ common to both states of block $i$.
The unshifted chain joins ends $4$ and $5$ in every cell to test parity.
A shift at block $i$ lets us isolate $b_i$ instead.

Place the cells in order and introduce the chain and the separate edge
\[
       s-A_1-B_1-A_2-B_2-\cdots-A_d-B_d-z,
       \qquad h_0h_1.
\]

All these vertices are ports.
Write $A_{d+1}=z$.
Join ends $2,3$ of each cell to ends $0,1$ of its successor, respectively.
Connect $s,h_0$ to $0,1$ of the first cell and $z,h_1$ to $2,3$ of the last.
Finally, connect $A_i$ to end $4$ of cell $i$ and $B_i$ to end $5$ through $p_iq_i$, with $p_i$ next to $B_i$.

We call $B_ip_i$ the \emph{direct edge} of bit $i$.
The intended path uses all wires, $h_0h_1$ and the \emph{unshifted} chain edges $A_jB_j$.
In particular, it joins ends $4,5$ of every cell through the chain.

\begin{figure}[!htbp]
\centering
\begin{tikzpicture}[x=.924cm,y=.91cm,font=\small]
\foreach \j/\u in {1/0,2/4.6,3/9.2}{
\begin{scope}[shift={(\u,0)}]
\draw[box](0,0) rectangle (3.35,1.6);
\node[ink] at (1.675,.94){Cell $\j$};
\draw[line](.73,0)--(.73,-2.52);
\draw[line](2.61,0)--(2.61,-.67);
\draw[outside,dash pattern=on 1.6pt off 1pt](2.61,-.67)--(2.61,-1.56);
\draw[route,line width=1.6pt](2.61,-1.56)--(2.61,-2.52);
\foreach \x/\y/\k in {0/1.31/0,0/.52/1,3.35/1.31/2,3.35/.52/3,.73/0/4,2.61/0/5,2.61/-.67/q_{\j},2.61/-1.56/p_{\j}}{\node[port] at (\x,\y) {$\k$};}
\node[steel,anchor=east,font=\scriptsize] at (2.52,-1.11) {Block $\j$};
\end{scope}}
\foreach \y in {1.31,.52}{
\draw[line] (-1.15,\y)--(-.21,\y) (3.56,\y)--(4.39,\y) (8.16,\y)--(8.99,\y) (12.76,\y)--(13.7,\y);}
\draw[line](-1.15,1.31)--(-1.75,1.31)--(-1.75,-2.52)--(14.3,-2.52)--(14.3,1.31)--(13.7,1.31);
\draw[line,rounded corners=2pt,preaction={draw=white,line width=4pt}](-1.15,.52)--(-.65,.91)--(-.65,2.19)--node[above,ink]{Return edge $h_0h_1$}(13.20,2.19)--(13.20,.91)--(13.7,.52);
\foreach \x/\k in {.73/A_1,2.61/B_1,5.33/A_2,7.21/B_2,9.93/A_3,11.81/B_3}{\node[port] at (\x,-2.52){$\k$};}
\foreach \x/\y/\k in {-1.15/1.31/s,13.7/1.31/z,-1.15/.52/h_0,13.7/.52/h_1}{\node[port] at (\x,\y){$\k$};}
\end{tikzpicture}
\caption{Three cells and the chain below them.
The dashed path $p_iq_i$ lies in block $i$, and the highlighted edge $B_ip_i$ connects it to the chain.
Selecting $A_iB_i$ joins ends $4,5$ of cell $i$.}\label{fig:row}
\end{figure}
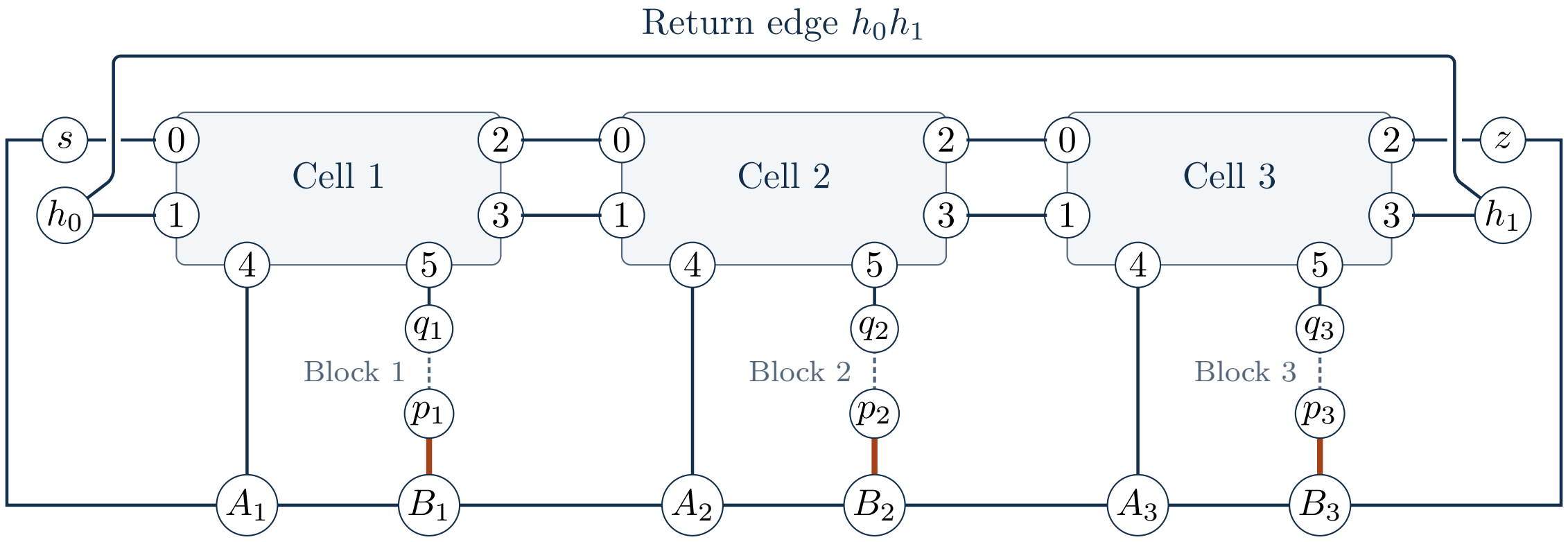

\paragraph{The Reference Wiring for Block $i$}
If an admissible path omits $B_ip_i$, the chain edges to its right must shift (\Cref{lem:gaps}).
To compare successive pairings of block $i$ under this shift, we temporarily join $s$ to the exposed pivot $p_i$.
The \emph{reference wiring} $\Env$ replaces $B_ip_i$ by $sp_i$, keeps all other wires and selects
\[
   h_0h_1,\qquad A_jB_j\ (j\le i),\qquad B_jA_{j+1}\ (j\ge i).
\]
The edge $sp_i$ is absent from $D$.
With the prescribed block pairings, the shift supplies the join $24$ at cell $i$ and the result is a single cycle exactly when $\beta_i=1$ (\Cref{lem:test}).

\subsection{The List of Changes}\label{sec:protect}

Fix $i$ and write $p=p_i$, $q=q_i$.
The list $TJT^{-1}$ must preserve the single-cycle test in $\Env$ even while readings of $x_i$ disagree.
The \emph{distinguished cell} $i$ contains no such reading.
We leave its gates intact while $T$ arranges the other cells and opens their gates.
Then $J$ changes the exposed readings and $T^{-1}$ restores the row (\Cref{lem:program}).

\paragraph{Work Pairs}
To let $T$ change a connection $uv$, replace it by $uw,ww',w'v$ with fresh ends $w,w'$.
Block $i$ controls the \emph{work pair} $ww'$ while $uw,w'v$ stay fixed.
Restoring $ww'$ restores the connection $uv$.
On $\Gmark$ of cell $i$ put $ff'$ in reference order.
This is the only work pair of block $i$ inside cell $i$.
First replace $pq,ff'$ by $pf',qf$.
Keep $qf$ until the last step.

If $\beta_i=0$, the pair $qf$ closes a separate cycle that survives until the last step.
If $\beta_i=1$, the change preserves a single cycle (\Cref{sec:order}).
Thus only the second case constrains how we arrange the remaining cells.

Place a work pair between $s$ and the first cell, with its end $r$ nearer $s$.
The path $pr$ through $s$ stays fixed.
To name the remaining ends, substitute the marked pairing $\Cell_1$ for cell $i$, even if $b_i$ is identically zero.
Leave the six ends of each other cell open and trace $\Env$ with $qf$ fixed.
Each block $j\ne i$ supplies $p_jq_j$ for either bit value.
Apart from $pr$, these paths give a matching on $p,r$ and the $6(d-1)$ open ends.
Use $pf'$ for the connection at $p$ and the pair just placed for the one at $r$.
On each remaining connection insert one work pair next to the boundary end with the lexicographically smaller pair of indices (cell, end).
We place no work pair on a chain edge, on $h_0h_1$ or on a reading pair.
The three possible boundary patterns are given in \Cref{tab:entry}.

In each other cell also reserve one work pair on each fixed gate pair, three per NOR gate and four per output gate.
Represent each boundary end or fixed gate end by the work end facing it.
For example, if the path from $u$ to $v$ passes through the work pair $ww'$ in that order, a target named $u$ acts on $w$ and one named $v$ acts on $w'$.
The fixed paths from $u$ to $w$ and from $w'$ to $v$ carry the resulting pairing back to the cell boundaries.
These representatives are distinct from each other and from the reading ends.
When undoing a gate restores a child's marks, their representatives acquire the child's local labels.
Thus all targets can be named from the wiring alone.

\paragraph{Generating the List}
In \Cref{alg:list}, $e_{j,k}$ denotes the representative of end $k$ of cell $j$.
Bare digits refer to the current cell until we switch to gate labels.
We process the left part $1,\ldots,i-1$ and then the right part $i+1,\ldots,d$.
Each cell goes in front of the preceding ones with joins $25,03$, entry $4$ and exit $1$.
We therefore open the gates in decreasing cell order (\Cref{lem:order}).

On the left, end $2$ of the current cell leads back to $3$ through the unprocessed cells.
Write this exterior path as $2h,\ldots,t'3$.
Call the intervening path from $h$ to $t'$ the \emph{insertion}.
For a direct join $23$ set $h=3$ and $t'=\bot$.
Only $2h$ is cut on this path, so $h$ still leads to $3$.
For $p0,2h,45\to p4,0h,25$ and its inverse, use these local labels in \Cref{fig:seven}.
\[
\begin{array}{c|cccccccc}
 \text{Local end}&0&1&2&3&4&5&6&7\\ \hline
 \text{Source}&p&0&h&2&5&4&\Hmark\text{ entry}&\Hmark\text{ exit}
\end{array}
\]
The step becomes $01,23,45\to05,12,34$ and borrows $\Hmark$ from the current cell.
If present, the insertion now lies in $03$ and can move to the front.

On the right we first combine the two paths of the remaining suffix into a single insertion in $03$ (\Cref{tab:right}).
The same three-target move then puts this insertion in front of the current cell.
The last cell already has both joins.

The operation $\Call{Target}{c_1,\ldots,c_k}$ appends and applies $\switch{c_1},\ldots,\switch{c_k}$ in order.
Record each opening step's inverse before updating the pairing, saving the old partner of $p$ for an ordinary change.
Within a gate operation, $0,1$ always denote $p$ and its partner at the start of the operation.
Empty index ranges contribute no steps.

\begin{algorithm}[!ht]
\caption{The List of Changes for Block $i$}\label{alg:list}
\small
\begin{algorithmic}[1]
\Require Work pairs for block $i$ and the readings of $x_i$ at value zero
\State\label{ln:enter} Start $T$ with $\switch{f'}$, then target $e_{1,0}$ if $i>1$ and $e_{2,4}$ otherwise (\Cref{tab:entry}).
\For{$j=1,\ldots,i-1$}\label{ln:left}
  \If{$j<i-1$}
    \State $(h,t')\gets(e_{j+1,0},e_{j+1,1})$ \Comment{Another left cell follows.}
  \ElsIf{$i<d$}
    \State $(h,t')\gets(e_{i+1,4},e_{i+1,0})$ \Comment{The right part supplies the insertion.}
  \Else
    \State $(h,t')\gets(3,\bot)$ \Comment{No insertion.}
  \EndIf
  \State Apply $p0,2h,45\to p4,0h,25$ and record its inverse with the same directed $\Hmark$ of cell $j$.
  \If{$t'\ne\bot$}
    \State $\Call{Target}{0,t',h}$ \Comment{Move the insertion to the front.}
  \EndIf
\EndFor
\If{$1<i<d$}\label{ln:bridge}
  \State $\Call{Target}{e_{1,1},e_{i+1,1},e_{i+1,0},e_{i+1,4}}$ \Comment{Enter the right part.}
\EndIf
\For{$j=i+1,\ldots,d-1$}\label{ln:right} \Comment{Cell $d$ already has both joins when reached.}
  \State $(a',b',c')\gets (e_{j+1,0},e_{j+1,4},e_{j+1,1})$ \Comment{First cell of the next suffix.}
  \State $\Call{Target}{0,5,a',4}$, then $\Call{Target}{0,c',b'}$
\EndFor
\For{each $j\ne i$ in decreasing order}\label{ln:gates}
  \State Undo the output gate of cell $j$ with targets $c,5,9,a,3,4,1$.
  \State Undo the NOR gates in both copies in preorder, left first, with targets $2,a,3,5,8,1$.
\EndFor
\State\label{ln:write} Set $u'$ to the current partner of $p$ and begin the writing list $J$ after $T$.
\For{each reading $(\ell,r,a,a',b,b')$ of $x_i$ in a fixed order}
  \State $\Call{Target}{a',a,b',\ell,u'}$
\EndFor
\State\label{ln:undo} \Return the concatenation of $T$, $J$ and the recorded inverses of $T$ in reverse order.
\end{algorithmic}
\end{algorithm}
\FloatBarrier

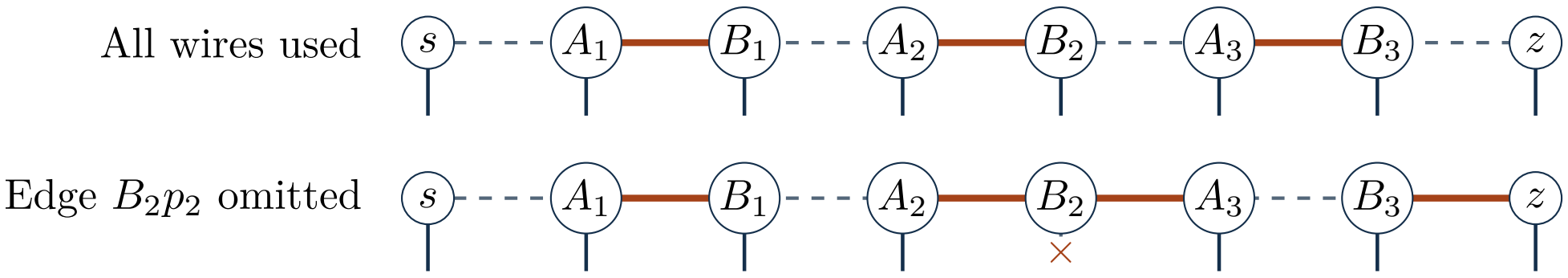
\begin{figure}[htbp]
\centering
\begin{tikzpicture}[font=\small,x=.87cm,y=.91cm]
\foreach \row/\txt in {0/All wires used,1/Edge $B_2p_2$ omitted}{
\begin{scope}[yshift=-\row*1.28cm]
\node[anchor=east] at (-.47,0){\txt};
\draw[outside] (0,0)--(10.5,0);
\ifnum\row=0
\foreach \j in {1,3,5}{\draw[route,line width=1.6pt] (1.5*\j,0)--++(1.5,0);}
\else
\draw[route,line width=1.6pt](1.5,0)--(3,0) (4.5,0)--(7.5,0) (9,0)--(10.5,0);
\fi
\foreach \j/\name in {0/s,1/A_1,2/B_1,3/A_2,4/B_2,5/A_3,6/B_3,7/z}{
\pgfmathtruncatemacro{\gap}{\row*(\j==4)}
\ifnum\gap=1 \draw[outside](6,0)--(6,-.66);\node[rust,fill=white,inner sep=.2pt] at (6,-.49){$\times$};
\else \draw[line](1.5*\j,0)--++(0,-.66);\fi
\node[port] at (1.5*\j,0) {$\name$};
}
\end{scope}}
\end{tikzpicture}
\caption{The solid segments show the selected chain edges for $d=3$.
Omitting $B_2p_2$ forces $B_2$ to use both horizontal edges and shifts the selection to its right.}\label{fig:chain}
\end{figure}

\paragraph{A Three-Cell Example}
Take $d=3$ and $i=2$ in \Cref{fig:row}.
Use the shifted chain in \Cref{fig:chain}.
We leave cell $2$ intact and arrange cells $1$ and $3$.
In cell $1$ the insertion runs from $h=e_{3,4}$ to $t'=e_{3,0}$ through cell $3$.
Its endpoints are the same for either value of cell $3$.

With bare digits denoting ends of cell $1$, the three-pair change replaces $p0,2h,45$ by $p4,0h,25$.
The insertion now lies between $0$ and $3$.
Targeting $0,t',h$ moves it ahead of cell $1$ and leaves the joins $03,25$ there.
After the four targets in the branch at \Cref{ln:bridge}, cell $3$ already has both joins.
The loop in \Cref{ln:right} is empty since $i+1=d$.
We open cell $3$ and then cell $1$, without evaluating either.

\FloatBarrier

\subsection{Assembling the Graph}\label{sec:assembly}

Choose all work pairs on the original wiring of \Cref{sec:chain} before inserting any of them.
Insert work pairs on the same connection in order of variable index, placing the local pair $p_iq_i$ first next to $B_i$.
For each $i$, implement the list of \Cref{alg:list} using \Cref{fig:step,fig:seven} and close the block as in \Cref{fig:block}.

On each $\Hmark$, insert all pairs $67$ borrowing that mark in order of block and step, after the work pairs on that mark.
The direction from output-gate end $7$ to output-gate end $6$ traverses \emph{each} borrowed pair from seven-cycle vertex $6$ to vertex $7$, including those in the inverse steps.
Replace each maximal path of fixed connections between ports by one wire.
Keep each $B_ip_i$ as a direct edge and subdivide every other wire once.
An admissible path that omits half of such a wire must have its other endpoint at the subdivision vertex.
It can therefore break at most one subdivided wire.
This completes $D$.

\begin{figure}[htbp]
\centering
\begin{tikzpicture}[font=\small,x=.91cm,y=.79cm]
\foreach \dx/\k/\q in {0/1/{q_D-1},8/2/{q_D}}{
\draw[box] (\dx,0) rectangle ++(5,1.9);
\node[ink] at (\dx+2.5,1.32) {$D_{\k}$};
\node at (\dx+2.5,.63) {$\q$ eligible ends};
}
\draw[route] (5,.95)--(8,.95);
\node[port] at (5,.95){$s_1$};
\node[port] at (8,.95){$s_2$};
\foreach \x in {1.3,2.15,3.65,9.35,10.2,11.7}{
\draw[line] (\x,0)--(6.5,-1.55);
\node[pin] at (\x,0){};
}
\foreach \x in {2.92,10.99}{\node[fill=pale,inner sep=.7pt] at (\x,0) {$\cdots$};}
\node[port] at (6.5,-1.55){$t$};
\end{tikzpicture}
\caption{The copies have $q_D$ and $q_D+1$ degree-two vertices before joining.
Deleting $t$ makes $s_1s_2$ the only edge between the copies.}\label{fig:join}
\end{figure}
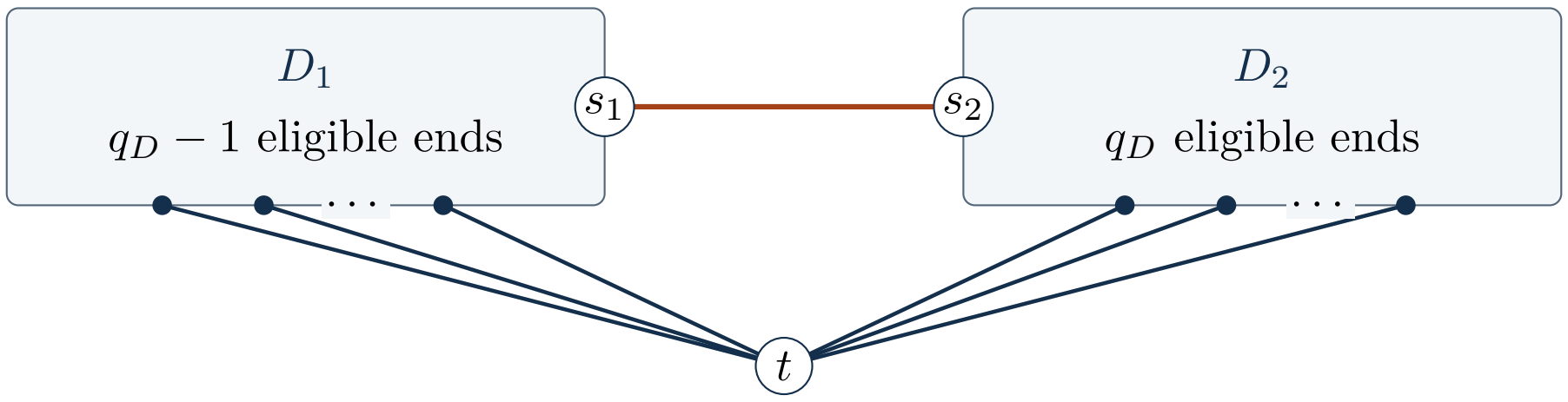

\paragraph{Joining Two Copies}
Let $q_D$ be the number of degree-two vertices of $D$.
Take copies $D_1,D_2$ with starts $s_1,s_2$ and copies $z_1,z_2$ of $z$.
Subdivide $h_0h_1$ once in $D_2$ only, so that the two copies together have an odd number of degree-two vertices.
To obtain $G$, join the starts and connect a new vertex $t$ to every other degree-two vertex of either copy (\Cref{fig:join}).

For $C^\star$ use the same string $x^\star$ in both copies.
Select the block choices in \Cref{eq:choice}, all wires, all $A_jB_j$ and $h_0h_1$, following both halves of the subdivided edge in $D_2$.
Join the two paths by $s_1s_2$ and the edges $tz_1,tz_2$.
\Cref{alg:reduce} summarizes the construction.
\Cref{app:example} traces it on a one-bit instance.

\begin{algorithm}[htbp]
\caption{From a \LEAF\ Instance to $(G,C^\star)$}\label{alg:reduce}
\small
\begin{algorithmic}[1]
\Require Neighbor circuit on $n$ bits with $0^n$ of degree one
\State Compute $b_1,\ldots,b_d$ and $x^\star=(R(0^n),0^{2M})$ by \Cref{lem:cube}.
\State Build each cell from two copies of its formula (\Cref{sec:formula}).
\State Connect the row to the chain and $h_0h_1$ and choose the work pairs (\Cref{sec:chain,sec:protect}).
\For{$i=1,\ldots,d$}
  \State Generate the list for block $i$ by \Cref{alg:list}.
  \State Build the steps in order using \Cref{fig:step} for two pairs and \Cref{fig:seven} for three.
  \State Close block $i$ as in \Cref{fig:block}.
\EndFor
\State Complete $D$ (\Cref{sec:assembly}), take copies $D_1,D_2$, and subdivide $h_0h_1$ once in $D_2$.
\State Add $s_1s_2$ and join a new vertex $t$ to every remaining degree-two vertex to obtain $G$.
\State Select all wires, all $A_jB_j$, $h_0h_1$ and the block choices for $x^\star$ in $D$.
\State Copy the path into $D_1,D_2$, using both halves of the subdivided edge in $D_2$.
\State Form $C^\star$ from both paths, $s_1s_2$ and the edges from $t$ to both copies of $z$ (\Cref{fig:join}).
\State \Return $(G,C^\star)$
\end{algorithmic}
\end{algorithm}

\section{Correctness}\label{sec:correctness}

Deleting $t$ from a Hamiltonian cycle of $G$ leaves a spanning path that must cross $s_1s_2$, the only edge between the copies.
Cutting that edge gives a path $P$ in each copy.
In the second copy we suppress the extra subdivision vertex on $h_0h_1$ before decoding, as justified in \Cref{sec:paths}.
The two rows of \Cref{eq:choice} suggest the decoding rule
\begin{equation}\label{eq:read}
 x_i=1\quad\Longleftrightarrow\quad P\text{ uses }p\alpha\text{ in block }i.
\end{equation}
We must show that each decoded string lies in $\Sol$ and determines its path uniquely.
We first verify the cells and chain (\Cref{sec:formula,sec:chain}) and use their pairings to analyze the list of changes (\Cref{sec:protect}).
This lets us prove that the blocks of \Cref{sec:steps} realize the required pairings.
We then exclude unintended endpoints and recover the two leaves by undoing the construction in \Cref{sec:assembly}.

\subsection{How the Row Tests Parity and Isolates One Formula}\label{sec:checkcell}

For now assume that each block supplies the readings of a fixed bit.
We need two properties of a cell.
Its boundary paths must encode its value, and its gates must open by the same instructions for either value.

\begin{lemma}[Cell Gadget]\label{lem:cell}
The cell for a formula $F$ of size $L$ uses $O(L)$ ends and realizes $\Cell_{F(x)}$ with the marks of \Cref{fig:cells}.
Adding $25,03$ gives a spanning path from $4$ to $1$.
Suppose a single cycle, traced from an outside pivot along its marked pair, traverses this path from $4$ to $1$.
A fixed sequence of $O(L)$ ordinary changes exposes every reading from $\ell$ to $r$, preserving a single cycle throughout.
\end{lemma}

\begin{proof}
We build each gate by a sequence of ordinary changes.
Reading the final pairs verifies the wiring in \Cref{sec:formula}, while reversing the changes gives the opening instructions in \Cref{alg:list}.
The two reading pairings give the base case.
Assume both children have the prescribed marked paths.

\paragraph{NOR Gates}
Start with the children's marks $23,45,67,89$ and the temporary pair $ab$.
Join the first head to $1$ and the new tail to $0$, and close through the pivot pair $01$.
Apply the targets $8,5,3,a,2,1$ as in \Cref{tab:nor}.

\begin{table}[htbp]
\centering
\caption{The same targets $8,5,3,a,2,1$ implement NOR for all four inputs.
Each position is measured in the current word, starting at zero.}\label{tab:nor}
\begin{tabular}{@{}cccc@{}}
\toprule
Input & Initial word & Positions & Final word\\
\midrule
$00$ & $0123456789ab$ & $8,4,6,10,4,2$ & $0129a567843b$\\
$01$ & $0123458976ab$ & $6,2,4,10,6,2$ & $012976a5843b$\\
$10$ & $0145326789ab$ & $8,6,2,10,8,6$ & $01487629a53b$\\
$11$ & $0145328976ab$ & $6,4,2,10,8,4$ & $01482976a53b$\\
\bottomrule
\end{tabular}
\end{table}

For instance, the first reversal in the first row gives $0876543219ab$, with target $5$ now at position four.
All positions in the table are positive and even.
By \Cref{lem:flip}, each row still describes one path after removing the temporary closure.
Read each final word in consecutive pairs.
For example, the first splits as $01\,|\,29\,|\,a5\,|\,67\,|\,84\,|\,3b$.
All four rows give the same unordered pairs.
Taking $A=(7,6)$ and $B=(a,5)$ as the new marks gives $[B,-A]$ in the first row and $[A,B]$ in the other three.
Thus the path represents the NOR of its children, and removing the marks leaves exactly $29,48,3b$.

\paragraph{Output Gate}
Insert the two copies' marks $23,45,89,ab$ and the temporary pairs $67,cd$.
Close through $01$ as before.
Since the copies compute the same formula, only the two inputs of \Cref{tab:top} occur.

\begin{table}[htbp]
\centering
\caption{The output gate applies the targets $4,3,a,9,5,c,1$ to two copies of the same formula.
Only equal inputs occur.}\label{tab:top}
\begin{tabular}{@{}cccc@{}}
\toprule
Input & Initial word & Positions & Final word\\
\midrule
$00$ & $0123456789abcd$ & $4,2,10,2,6,12,6$ & $01243bc9a8765d$\\
$11$ & $01453267ab98cd$ & $2,4,8,10,4,12,8$ & $014267a8c9b35d$\\
\bottomrule
\end{tabular}
\end{table}

Both final words give the four fixed pairs $24,5d,\Gmark,\Hmark$ and two joins $A=(3,b)$ and $B=(a,8)$.
These joins are $25,03$ in cell notation.

Reading the final words from the left head to the new tail gives the two traversals below, now in cell notation.
\[
\begin{array}{c@{\qquad}l}
 F(x)=0 & 4-2\xrightarrow{A}5\xrightarrow{\Gmark}0\xrightarrow{B}3\xrightarrow{\Hmark}1,\\[2pt]
 F(x)=1 & 4\xrightarrow{-\Hmark}0\xrightarrow{B}3\xrightarrow{\Gmark}5\xrightarrow{-A}2-1 .
\end{array}
\]
Deleting the two joins $A,B$ gives exactly the paths and mark directions of \Cref{fig:cells}.
By \Cref{lem:flip} every intermediate word describes a single cycle.
Starting from the readings and arguing up the two trees shows at the same time that the paths cover every internal vertex.

\paragraph{Opening the Cell}
With $25,03$ in place, the cycle enters the cell at $4$ and leaves at $1$.
Switch to gate labels, calling $p$ and its current partner $0,1$.
The paths from $1$ to the head and from the tail back to $0$ play the role of the temporary closure.
In these labels the joins $25,03$ become $3b,a8$, so we start with a final word of \Cref{tab:top}.

Undo each gate by targeting the displaced partners of $p$ in reverse order.
For the output gate this gives $c,5,9,a,3,4,1$.
The first target $c$ is at position $6$ for $00$ and $8$ for $11$.
Both positions are even, so the same instruction works without knowing the input.
For a NOR gate the forward targets $8,5,3,a,2,1$ displace $1,8,5,3,a,2$, giving inverse targets $2,a,3,5,8,1$.

Undoing a gate restores $01$ and the children's marks.
For instance, the restored $23,45$ of the left child become $(7,6),(a,5)$ in that child's labels if it is a NOR gate.
Each child is traversed from head to tail, so we can continue in preorder, left first.
This exposes every reading in the required direction with $O(1)$ changes per gate.
\end{proof}

\paragraph{The Row of Cells}
We now connect the cells as in \Cref{sec:chain} and write $\beta_i=b_i(x_{-i})$.
Part~\textup{(i)} identifies the desired paths, part~\textup{(ii)} rules out a shift of the entire chain, and part~\textup{(iii)} gives the test to preserve while changing $x_i$.

\begin{lemma}[Row of Cells]\label{lem:test}
Suppose all blocks supply the prescribed pairs for $x$ and $h_0h_1$ is selected.
\begin{enumerate}[label=\textup{(\roman*)}]
\item With all wires and the unshifted chain edges, we obtain a spanning path from $s$ to $z$ if and only if $\bigoplus_j\beta_j=1$.
\item With $sA_1$ and all $B_jA_{j+1}$ in place of the unshifted edges, and with only the half-wire incident to $s$ omitted, a separate cycle remains.
\item With the reference wiring $\Env$ we obtain a single cycle if and only if $\beta_i=1$.
\end{enumerate}
\end{lemma}

\begin{proof}
An exterior path joining two ends of a cell acts as an extra pair.
For example, adding $45$ to $\Cell_0$ joins $05$ and $42$ into $02$.
Tracing \Cref{fig:cells} gives the following four completions, none of which creates an internal cycle.
\[
\begin{array}{c|cc}
   \text{added pair}&\Cell_0&\Cell_1\\ \hline
   45&02,13&03,12\\
   25&04,13&04,13
\end{array}
\]
For (i), the unshifted chain adds $45$ at each cell.
The lower ends of the two tracks are joined by $h_0h_1$.
With odd parity the tracks join $s$ to $h_1$ and $h_0$ to $z$, so the edge $h_0h_1$ splices them into one path.
With even parity $h_0$ already leads to $h_1$, so this edge closes a separate cycle.

For (ii), the last cell has the join $25$ through $z$.
The second row gives $04,13$ for either value.
The path $04$ joins end $2$ of the preceding cell to its end $5$ via the shifted chain.
Inductively, any such suffix folds into two paths, one from $0$ to $4$ of its first cell and one from $1$ of its first cell to $3$ of its last.
Applying this to the entire row, the second path closes through $h_0h_1$.

For (iii), the cells to the left of $i$ have the join $45$ and the cells to its right fold as in (ii).
For example, take $i=2$ in \Cref{fig:row} and omit $B_2p_2$ as in \Cref{fig:chain}.
Whatever its value, cell $3$ supplies $04$.
From end $2$ of cell $2$ we follow this path through cell $3$, then return via $A_3,B_2,A_2$ to end $4$ of cell $2$.

The same join $24$ appears for any $i$.
For $i<d$, follow end $2$ of cell $i$ through the suffix path $04$, then through $A_{i+1},B_i,A_i$ to end $4$ of cell $i$.
For $i=d$ the path through $z,B_d,A_d$ gives the same join $24$.
It remains to see why this join isolates $\beta_i$.
At value zero it closes a separate cycle with the cell's own pair $24$.
At value one the added $24$ splices $04$ and $21$ into $01$, leaving $35$.
Starting at $s$, traverse one left track, the pair $01$, the other left track, the edge $h_0h_1$, the remaining path on the right, and the pair $35$.
The connection through $q_i,p_i$ returns to $s$.
This traverses everything once, with the same description when either side is empty.
\end{proof}

\subsection{Preserving the Single-Cycle Test at Every Step}\label{sec:order}

Fix $x_{-i}$ and write $p=p_i$, $q=q_i$.
Let $M_j$ be the pairing after $j$ changes in \Cref{alg:list}.
Write $\chi_i(M_j)$ for the single-cycle indicator in $\Env$ when block $i$ supplies $M_j$ and the other blocks supply the pairs for $x_{-i}$.
Our goal is to prove
\[
       \chi_i(M_j)=b_i(x_{-i})=\beta_i
       \qquad (0\le j\le m).
\]
For the two prescribed bit values, \Cref{lem:test} gives the same answer because $b_i$ ignores $x_i$.
Between them the readings may disagree, so we must track connectivity directly.

Consider the first change $pq,ff'\to pf',qf$ at $\Gmark$ in cell $i$ (\Cref{fig:cells}).

If $\beta_i=0$, the path from $q$ through $5$ toward $0$ meets $f$ first.
Thus $qf$ closes a separate cycle.
It contains no other work pair of block $i$ and no reading of $x_i$, so it survives until the last step.

If $\beta_i=1$, the path from $q$ through $5$ toward $3$ meets $f'$ first.
From $p$ we now reach $f'$, traverse this segment backward to $q$ and take $qf$ toward $3$, preserving the single cycle.

We can therefore analyze the ordering with $\Cell_1$ at cell $i$.
The resulting instructions act on the same named work pairs for either value of $\beta_i$.
For the other cells we must obtain the traversal from $4$ to $1$ required by \Cref{lem:cell} for either value.

\begin{lemma}[Ordering the Cells]\label{lem:order}
Use $\Cell_1$ at the distinguished cell in the reference wiring.
Just before \Cref{ln:gates} of \Cref{alg:list}, the cells other than $i$ occur in decreasing order on the cycle starting at $p$.
Each has the joins $25,03$ and is traversed from $4$ to $1$.
All changes up to this point preserve a single cycle, and the targets are independent of the other bits.
\end{lemma}

\begin{proof}
We maintain a path of arranged cells on the return to $p$.
Each new cell goes at the front with joins $25,03$ and direction $4$ to $1$.
On the left we must move one path past the current cell.
On the right we first combine two suffix paths and then use the same move.

\paragraph{Entering the Row (\Cref{ln:enter})}
Each cell to the left of $i$ has the join $45$.
Call ends $0,1$ of the first left cell $L,R$ and ends $2,3$ of the last $X,Y$.
Joining $X,Y$ gives a single path $LR$ regardless of the crossings.
On the right call ends $0,4,1$ of the first cell $a,b,c$ and end $3$ of the last $e$.
The suffix in \Cref{lem:test} gives paths $ab,ce$.
Omit labels for an empty part.

With both parts present, $04,12,53$ of cell $i$ give $Xb,Ya,pc$, respectively.
The return through $h_0h_1$ joins $R$ to $e$.
If there is no left part, $r$ goes to $b$ and $e$ goes to $a$.
If there is no right part, $X$ and $Y$ are joined and $p$ goes to $R$.
In the first row of \Cref{tab:entry}, $Xb,ba,aY$ join $X$ to $Y$.
Treating the resulting $RL$ as fixed, we read $pc\,|\,eR\,|\,Lr$, where bars separate the pairs being considered.
Since $d\ge2$, at least one part is present.
The target positions in the three rows are $4,2,4$.

\begin{table}[htbp]
\centering
\caption{Entering the first nonempty part.
The words show only the pairs needed for the change.
In the first row the path from $L$ to $R$ uses the path $ba$ between $X$ and $Y$.}\label{tab:entry}
\begin{tabular}{@{}lcccc@{}}
\toprule
Parts present & Boundary pairs & Word & Target & Result\\
\midrule
Both & $rL,pc,Re,Xb,Ya$ & $pceRLr$ & $L$ & $pLRecr$\\
Left & $rL,pR,XY$ & $pRLr$ & $L$ & $pLRr$\\
Right & $rb,pc,ea$ & $pceabr$ & $b$ & $pbaecr$\\
\bottomrule
\end{tabular}
\end{table}
\FloatBarrier
\paragraph{Why the Left Part Needs a Three-Pair Change}
Let $w$ be the partner of end $1$ of the current left cell.
The path from $w$ back to $p$ contains the arranged cells.
Write $23$ for the entire path joining ends $2,3$ outside the cell.
We want to replace $\U$ by $\V$, where
\[
        \U=(p0,1w,23,45),\qquad \V=(p4,1w,03,25).
\]
The traversal words follow by alternating exterior and cell pairs.
For instance, the first word uses $p0,54,23,1w$ from $\U$ and $05,42,31$ from $\Cell_0$.
\[
\begin{array}{c@{\qquad}cc}
 &\Cell_0&\Cell_1\\ \hline
\U &p054231w &p045321w\\
\V &p425031w &p403521w .
\end{array}
\]
All four words give a single cycle.
By \Cref{lem:flip}, the legal targets in $\U$ are $\{5,2,1\}$ and $\{4,3,1\}$, respectively.
Only $1$ works for both, giving $p132450w$ and $p123540w$.
Now only $0$ works for both, undoing the change.
Thus no common sequence of ordinary changes on these eight ends with pivot $p$ reaches $\V$.
We keep $1w$ and change the other three pairs at once.
This is the step implemented by the seven-cycle in \Cref{fig:seven}.

\paragraph{Moving a Path to the Front}
Both words of $\V$ traverse $03$ from $0$ to $3$.
If this join contains an insertion $ht'$, keeping only $p4,0h,t'3$ gives the same word $p40ht'3$ in both cases.
The targets $0,t',h$ at positions $2,4,2$ give $pht'403$, hence $ph,t'4,03$.
The insertion now precedes the cell, which has the joins $25,03$.

\paragraph{Left Part (\Cref{ln:left})}
If the left part is present, \Cref{tab:entry} puts $p$ at end $0$ of its first cell.
The cell has the arrangement $\U$, possibly with a path inserted at $23$.
Indeed, if there is another left cell, the path goes from $0$ to $1$ of that next cell through the rest of the two tracks.
At their far end these tracks are joined by $XY$, or by $Xb$, the right path $ba$, and $aY$.
At the last left cell, the inserted path is just $ba$ if the right part exists and is empty otherwise.

Cutting only $2h$ on the path $23$ leaves $h$ connected to $3$.
Thus the change from $\U$ to $\V$ is precisely $p0,2h,45\to p4,0h,25$.
If $h=3$, the left part is finished.
Otherwise the insertion now lies in $03$.
Move it to the front as above.
If another left cell follows, $h,t'$ are its ends $0,1$.
The pairs $ph,t'4$ put that cell in $\U$, with the current cell first on its return path.
For the last left cell with a nonempty right part, $(h,t')=(b,a)$, giving $pb,a4,03$.

Just before each three-pair change, the path from $h$ to $3$ and the return from $1$ to $p$ account for the rest of the cycle outside the cell and the changing pairs.
We use this in \Cref{sec:exclude}.

\paragraph{Right Part (\Cref{ln:bridge,ln:right})}
When both parts are present, write $K$ for end $4$ of the last left cell.
The arranged left cells now form a path $KR$.
Combining $pb,aK$ with the unchanged $Re,cr$ from \Cref{tab:entry} gives $pb\,|\,aK\,|\,Re\,|\,cr$.
Targets $R,c,a,b$ at positions $4,6,4,2$ turn $pbaKRecr$ into $pbaecKRr$, exchanging $KR$ and $ec$.
With only a right part, \Cref{tab:entry} already gives $pbaecr$.
In either case we have the following invariant for the remaining suffix.
The pairs $pb,ae$ are present, and the path from $c$ back to $p$ contains the arranged cells.

For a single remaining cell these pairs are $p4,03$, and $25$ is already present.
Otherwise let $a',b',c'$ denote ends $0,4,1$ of the next cell and put $e'=e$.
The suffix starting there has paths $a'b',c'e'$.
Writing $w$ for the partner of end $1$ of the current cell, we have $p4,2a',5b',0e',3c',1w$.
The four targets $0,5,a',4$ move both suffix paths into $03$ for either cell value (\Cref{tab:right}).

\begin{table}[htbp]
\centering\small
\caption{Moving the two paths of the next suffix into $03$.
Primes are suppressed in the words.}\label{tab:right}
\begin{tabular}{@{}cccc@{}}
\toprule
Value & Initial word & Positions & Final word\\
\midrule
$0$ & $p42ab50ec31w$ & $6,2,4,6$ & $p4250baec31w$\\
$1$ & $p40ec35ba21w$ & $2,6,8,4$ & $p40baec3521w$\\
\bottomrule
\end{tabular}
\end{table}

\FloatBarrier
Both rows give $p4,25,0b',a'e',c'3$ and the unchanged $1w$.
The insertion at $03$ now runs from $b'$ along the first suffix path to $a'$, across $a'e'$, and back along the second to $c'$.
Moving the inserted path to the front, with targets $0,c',b'$, gives $pb',a'e',c'4$ and the desired $03,25$ at the current cell.
This restores the suffix invariant with $c'$ returning through the newly arranged cell.
All targets depend only on the wiring.
\end{proof}

\Cref{lem:order} arranges the cells and \Cref{lem:cell} opens their gates.
It remains to change the readings and reverse the opening even if every other formula changes value.

\begin{lemma}[Changing a Variable]\label{lem:program}
For each $i$, \Cref{alg:list} generates a single list $TJT^{-1}$ of $m=O(N)$ changes from the wiring alone.
The list changes every reading of $x_i$ from zero to one and restores all work pairs.
For every assignment $x_{-i}$ and every $0\le j\le m$, the pairing $M_j$ after $j$ changes satisfies $\chi_i(M_j)=b_i(x_{-i})$.
\end{lemma}

\begin{proof}
First use the marked system $\Cell_1$ at cell $i$.
This leaves every reading of $x_i$ in place since cell $i$ has no such reading.
By \Cref{lem:order,lem:cell}, opening the remaining cells in traversal order (\Cref{ln:gates}) exposes every reading of $x_i$ from $\ell$ to $r$.
All gate labels used in this opening refer to work ends.
Indeed, the joins $25,03$ and the fixed gate pairs have representatives by construction, and undoing a gate exposes its children's marks on the same set of work ends.
Thus the entire opening acts only on work pairs.

\paragraph{Writing the Bit (\Cref{ln:write})}
Let $u'$ be the current partner of $p$.
For a single reading we need the following change of traversal word.
\[
        p\,u'\,|\,\ell a\,|\,a'b\,|\,b'r
          \quad\longrightarrow\quad
        p\,u'\,|\,\ell b\,|\,b'a'\,|\,ar .
\]
The targets $a',a,b',\ell,u'$ occur at positions $4,2,6,4,2$ and give exactly this rearrangement.
The pair $pu'$ and the two outside paths return to their original positions.
We can therefore process the readings one at a time in any fixed order.
While the readings are being changed, the gates are open, so the two copies of a formula need not agree at intermediate steps.

\paragraph{Reversing the Opening (\Cref{ln:undo})}
Changing $x_i$ may change every other cell.
Let $W_j$ be the work pairs after $j$ opening steps and $R_b$ the pairs for all readings of $x_i$ at value $b$.
Their end sets are disjoint.
Opening changes only work pairs, so $W_j$ is independent of $b$.
For $k$ opening steps the three stages are
\[
 W_0\cup R_0 \ \xrightarrow{\text{open}}\ W_k\cup R_0
 \ \xrightarrow{\text{write}}\ W_k\cup R_1
 \ \xrightarrow{\text{undo opening}}\ W_0\cup R_1 .
\]
Reversing the opening visits $W_j\cup R_1$ for $j=k,k-1,\ldots,0$.
These are exactly the opening states for the \emph{new} assignment in reverse order.
The formal distinguished system remains $\Cell_1$, and the actual value $\beta_i$ is unchanged because $b_i$ ignores $x_i$.
Applying the forward argument to this assignment proves connectivity throughout the return.
This proves the indicator claim when $\beta_i=1$.

The updates of the named pairs are independent of the actual value of $\beta_i$.
In particular the list is well defined and has the asserted final pairing even if $b_i$ is identically zero.
If $\beta_i=0$, the initial and final states have indicator zero by \Cref{lem:test}, and the separate cycle through $qf$ identified above survives between them.
Each cell, gate, and reading contributes $O(1)$ changes, for a total of $O(N)$.
\end{proof}

\subsection{Why a Complete Block Has Exactly Two States}\label{sec:complete}

We now show how the block of \Cref{sec:steps} realizes the list of \Cref{lem:program}.
Consecutive left choices advance the pairing one step at a time.
Right choices merely extend paths, preserving the pairing already reached.

For this argument we expand each intact wire into its fixed path and leave the outside connections at the named ends open.
Expansion preserves connectivity and the number of closed components.
Every vertex inside a step has degree three in $D$ and hence degree two on an admissible path.

\begin{lemma}[Step Gadgets]\label{lem:step}
Suppose every port on the ordinary vertex or the seven-cycle uses its incident wire edge, and every vertex of the step has selected degree two.
Exactly one attachment is selected, and either choice determines the internal edges uniquely.
In the partial block realizing state $j-1$ with temporary edge $pv_{j-1}$, appending step $j$ with its right attachment preserves that state.
Selecting the left attachment and replacing $pv_{j-1}$ by $pv_j$ realizes state $j$.
Both choices in a seven-cycle preserve $67$.
\end{lemma}

\begin{proof}
For an ordinary change $pa,bc\to pc,ab$, the wire at $o_j$ leaves room for one attachment (\Cref{fig:step}).
Choosing right sends the new $b$ to $c$ and leaves $p$ connected to $a$.
Choosing left sends $b$ to $a$ and the new temporary edge sends $p$ to $c$.

Consider next the seven-cycle of \Cref{fig:seven}.
Remove $pv_{j-1}$ from the incoming state.
In a forward step the pairs $01,23,45$ lead from $v_{j-1}$, the old $2$ and the old $4$ to ends $1,3,5$, respectively.
In an inverse step the pairs $05,12,34$ lead from the same vertices to $5,1,3$.
This explains the two rows of the wiring table in \Cref{sec:steps}.
Thus the path available outside each cycle vertex $k$ leads to end $k$ for either direction of the change.

With all five wires used, exactly one attachment is selected.
Indeed the number of edges leaving the cycle must be even, since its seven vertices each have selected degree two.
The vertex at the unused attachment takes both cycle edges.
Both neighbors now have degree two, so the four remaining vertices must pair consecutively along a path.
In the first panel of \Cref{fig:seven}, for instance, the pivot reaches end $1$ via $v_{j-1}$, vertex $1$ pairs $2$ with $3$, and $4$ reaches end $5$ via $v_j$.
The mark passes straight through $67$.

Choosing left instead gives $05$ via $pv_j$ and forces $12$, the path $3$--$5$--$4$ and $67$.
The inverse step interchanges the two choices.
\end{proof}

\paragraph{Concatenating Steps}
The incoming pairing in \Cref{lem:step} matters when a step uses its left attachment.
We also need to know what a right attachment does to an \emph{earlier} pairing.
For $0\le r\le k\le m$, consider just the first $k$ steps with left attachments through step $r$, right attachments thereafter and temporary edge $pv_r$.
We claim that this partial block is a system of vertex-disjoint paths realizing $M_r$, with a separate through path $67$ for each borrowed mark, covering every vertex and containing no cycle.

For $k=0$ the initial pairs, including $pv_0$, give the claim.
Suppose we append step $k$ to the first $k-1$ steps.
For $r<k$ the right attachment only extends names.
At an ordinary step the extension runs from the new $b$ through $v_k$ to the old $b$.
In a forward seven-cycle the extensions from $2$ and $4$ reach the old $2$ via $1,3$ and the old $4$ via $5,v_k$, respectively.
In an inverse seven-cycle they reach the old $2$ via $1,v_k$ and the old $4$ via $5,3$.
These extensions are disjoint and use fresh vertices.
They preserve every earlier pairing, regardless of how the extended ends were paired in $M_r$.

For $r=k$, start with $M_{k-1}$ and use the left attachment as in \Cref{lem:step}.
In this incoming pairing the extended ends lie on distinct paths disjoint from the pivot path.
The local replacement reconnects these paths into the displayed new pairs and covers the new vertices, with $67$ kept separate in a seven-cycle.
This proves the claim by induction.

Now leave step $j$ open, with all earlier steps left and all later steps right.
Omit its internal vertices and both attachments, keep the ends of the incident wires, and remove the temporary pivot edge.
The prefix exposes the paths of $M_{j-1}$ with the temporary edge removed, and the suffix extends each exposed name separately.
The path starting at $v_{j-1}$ can have length zero, as it does for $j=1$ when $v_0$ itself carries $q$.
Thus the same exterior, including any closed components outside the step, serves for the two normal completions and for testing a gap.
For an ordinary step the exposed labels are $p,a,b,c$.
For a seven-cycle they are $0,\ldots,5$ and the two sides $6,7$ of the borrowed mark in their fixed reference order.

We now remove the temporary pivot edge and close the block as in \Cref{fig:block}.
We show that the two rows of \Cref{eq:choice} exhaust the possibilities.

\begin{lemma}[Complete Blocks]\label{lem:whole}
A complete block admits exactly two choices of internal edges giving degree two at every vertex.
Each choice gives a unique collection of paths realizing the corresponding bit.
The edge $p\alpha$ is selected exactly for bit value one.
\end{lemma}

\begin{proof}
The first change $pq,ff'\to pf',qf$ extends $f$, as does its inverse at the last step.
No intermediate step touches $qf$.
Thus $q$ stays at $v_0$ throughout.
In the last state the path starting at $v_m$ leads to $v_0$, since the final pair of the pivot is again $pq$.
The wire at $p$ leaves room for exactly one of $p\omega,p\alpha$.

The wires $\omega v_0,\alpha Z$ are used.
Choosing $p\omega$ excludes $\omega Z,p\alpha$, forcing $QZ,\alpha v_0$.
Now $v_0$ has degree two, so the first step must choose right, and likewise each successive step.
The path from $p$ through $\omega,v_0,\alpha,Z$ to $Q$ gives the pair $pq$.
The remaining pairs are the initial ones.
Choosing $p\alpha$ similarly forces $\omega Z,v_mQ$.
Starting at $v_m$ and working backwards forces every step to choose left.
The path from $p$ through $\alpha,Z,\omega$ reaches $v_0$, follows the final path to $v_m$, and ends at $Q$.
This again gives $pq$, with the remaining pairs now the final ones.
In both cases the choices inside the steps are forced.
By \Cref{lem:program}, the two pairings differ only in the readings of $x_i$.
Even if $x_i$ has no readings, the two edge sets are distinguished by $p\alpha$.
\end{proof}

\paragraph{Verifying the Assembly}
We must check that suppressing temporary vertices in \Cref{sec:assembly} produces wires between ports.
A complete block restores its work pairs on shared connections, and each intact seven-cycle extends its mark.
Each transfer of a name gives the old end an extension and the new end the outside connection.
Thus every port has one wire and each temporary vertex has degree two.
A cycle of temporary vertices would persist after completing all blocks and deleting the chain edges and $h_0h_1$.
Represent each block path by its pair of ends.
No cycle lies inside a block or a single cell by \Cref{lem:whole,lem:cell}.
A cycle crossing between cells would have to avoid ends $4,5$, since both lead to chain vertices of degree one after the deletion.
Every remaining cell path joins opposite sides (\Cref{fig:cells}), so a traversal crossing to the right must continue to cells of strictly increasing index.
It cannot close.

Suppressing temporary vertices therefore pairs the ports perfectly.
The direct edges join distinct blocks to the chain, and each other wire has its own subdivision vertex, so $D$ is simple.
A block with $m$ steps and $k$ seven-cycles has $(m+1)+5+(m-k)+5k=2m+6+4k$ ports of internal degree two, from the $v_j$, closing path, ordinary steps and seven-cycles, respectively.
Its remaining vertices have degree three.
Thus the degree-two vertices of $D$ are precisely $s,z,h_0,h_1$ and the subdivision vertices.

\subsection{Excluding Unintended Endpoints}\label{sec:exclude}

We now show that every admissible path leaves all blocks complete.
A degree count shows that an incomplete block forces the shift in \Cref{fig:chain}.
A second count identifies a single step in that block.
Closing the path there lets us apply the invariant of \Cref{lem:program}.

\begin{lemma}[Chain Edges]\label{lem:gaps}
An admissible path using the wire at $s$ has one of the following forms.
\begin{enumerate}[label=\textup{(\roman*)}]
\item It uses all wires, the chain edges $A_jB_j$ for all $j$, and ends at $z$.
\item It omits one direct edge $B_ip_i$ and exactly one half of a subdivided wire, at a port of block $i$.
It uses the chain edges $A_jB_j$ for $j\leq i$ and $B_jA_{j+1}$ for $j\geq i$.
\end{enumerate}
If the path uses $sA_1$, all blocks are complete and its other chain edges are $B_jA_{j+1}$ for all $j$.
\end{lemma}

\begin{proof}
The edge $h_0h_1$ must be used, for otherwise both vertices would be ends.
A subdivided wire can lose at most one half, and then its subdivision vertex is the unique end other than $s$.
At $z,h_0,h_1$ a missing half-wire would make both its endpoints ends, which is impossible.

Every vertex in a block has path degree two since its graph degree is three.
The subdivision vertices lie outside the block, so even a wire between two of its ports contributes one boundary edge per used half.
Summing path degrees over the block and subtracting twice the number of selected internal edges shows that the number of used ports is even.
Since the block has an even number of ports, it also has an even number of gaps.
It has only one direct edge, and at most one subdivided wire in the entire graph can lose a half.
Thus an incomplete block has exactly two gaps, one of each kind.
This accounts for the unique end other than $s$, so no other block or $A_j$ can have a gap.

Let $m_A,m_B$ count gaps among the $A_j,B_j$, respectively, and let $\lambda,\rho$ indicate use of $sA_1,B_dz$.
Each $A_j$ or $B_j$ uses one chain edge plus one for a gap.
Counting the selected edges between the two sets from either side gives
\[
                  d+m_A-\lambda=d+m_B-\rho.
\]
Suppose $\lambda=0$.
If $m_B=0$, then $m_A+\rho=0$, so $z$ is the other end and all wires are intact.
If $m_B>0$, a missing $B_ip_i$ forces a gap on a subdivided wire in block $i$.
This uses up the only missing half-wire, so $m_B=1$ and $m_A=0$.
The count then gives $\rho=1$.
For $\lambda=1$ the subdivision vertex on the wire at $s$ is already the other end, so $m_A=m_B=0$ and $\rho=1$.
Starting at $s$, the required degrees now force the chain edges in order.
\end{proof}

In case~\textup{(ii)} of \Cref{lem:gaps}, the chain edges are exactly those of $\Env$.
The next lemma rules out this case by comparing the closure of the path with two consecutive states of block $i$.

\begin{lemma}[Direct Edges]\label{lem:exclude}
Every admissible path uses all direct edges.
\end{lemma}

\begin{proof}
Suppose the path omits $B_ip_i$.
Write $p=p_i$, $q=q_i$.
By \Cref{lem:gaps}, block $i$ has one more gap, at a port $y$.
Let $t_y$ be the subdivision vertex on the wire at $y$.
The endpoints are $s,t_y$, so closing the path with an artificial edge $st_y$ must give a single cycle.
Both internal edges at $p$ are used.
If $y=\omega$, the missing wire forces $\omega Z$, closing the cycle $p,\alpha,Z,\omega$ via the intact wire $\alpha Z$.
Similarly $y=\alpha$ closes $p,\omega,v_0,\alpha$.
Both miss $s$.

\paragraph{Locating the Step}
The wire halves at $\alpha$ and $\omega$ are used along with $p\alpha,p\omega$, ruling out $\alpha v_0$ and $\omega Z$.
Count $v_mQ,ZQ$ as the two attachments of $Q$.
Each of $v_0,\ldots,v_m,Z$ can use at most one wire edge and hence needs at least one attachment.
Each step with no gap at its ordinary vertex or cycle ports supplies exactly one by the degree count in \Cref{lem:step}.
So does $Q$ if its wire is used.
If the gap were at one of $v_0,\ldots,v_m,Z$, the $m$ steps and $Q$ would supply only $m+1$ attachments.
Thus the gap lies in a step or at $Q$.
Both attachments there must be used to reach $m+2$, and each of $v_0,\ldots,v_m,Z$ receives exactly one.
In particular the wires $\omega v_0,\alpha Z$ are intact.
Working inwards from $v_0$ and $Z$ forces all earlier steps left and all later steps right.

If the gap is at $Q$, the path from $v_0$ through $\omega,p,\alpha,Z,Q,v_m$ returns to $v_0$ on the final path of the block.
This cycle misses $s$.
Otherwise $ZQ$ is selected.
Write $p_{\mathrm{phys}}$ for the vertex $p_i$ of the actual graph.
The path from $v_0$ through $\omega,p_{\mathrm{phys}},\alpha,Z$ to $Q$ merely extends the name $q$ from $v_0$ to its outside connection.

\paragraph{The Common Exterior}
Let $j$ be the exceptional step.
Remove $o_j$ or the vertices of the seven-cycle from the path, keeping $v_{j-1},v_j$ and the outside ends of all incident wires, including $t_y$.
If a wire joins two ports of the removed step, its subdivision vertex represents a path of length zero with two free ends.
Call the remaining paths and any closed components the exterior $F$.
In all three completions below, the fixed path from $v_0$ through $p_{\mathrm{phys}}$ to $Q$ carries $q$ to the same outside connection.
We can therefore suppress its internal vertices in the comparison.
The free end at $s$ plays the role of the abstract pivot $p$.

Every other block is complete by \Cref{lem:gaps} and supplies a fixed bit by \Cref{lem:whole}.
By the concatenation argument in \Cref{sec:complete}, the prefix of left choices exposes $M_{j-1}$ without its temporary pivot edge, and the suffix of right choices only extends names.
The following three completions leave every path and closed component of $F$ unchanged.
\begin{itemize}
\item Restore the missing half-wire, choose only the right attachment and add $sv_{j-1}$.
This join represents $sp_i$ in $\Env$ followed by the temporary edge $p_iv_{j-1}$, giving indicator $\chi_i(M_{j-1})$.
\item Restore the missing half-wire, choose only the left attachment and add $sv_j$.
The temporary edge is now $p_iv_j$, giving indicator $\chi_i(M_j)$.
\item Keep the gap and both attachments as in the actual path.
Closing by $st_y$ pairs the pivot with the exposed wire end.
\end{itemize}
The first two indicators agree by \Cref{lem:program}.
We show that the third is zero, using the four-end identity for an ordinary step and a separate analysis for a seven-cycle.

\paragraph{Ordinary Change}
Write the step as $pa,bc\longrightarrow pc,ab$.
The two attachments join $a$ to $c$ through $o_j$.
Since $o_j$ carries the new $b$, closing with $st_y$ pairs $p$ with $b$ (\Cref{fig:step}).
Writing $\chi_F$ for the indicator on this exterior, \Cref{eq:four,lem:program} give
\[
  \begin{aligned}
    \chi_F(pb,ac)&=\chi_F(pa,bc)\oplus\chi_F(pc,ab)\\
                 &=\chi_i(M_{j-1})\oplus\chi_i(M_j)
                   =\beta_i\oplus\beta_i=0.
  \end{aligned}
\]
The closure of an admissible path would have indicator one.

\paragraph{Three-Pair Change}
Here the four-end identity no longer applies.
We need both the attachment count and the way the rest of the graph connects the exposed ends.
For example, with a gap at $3$, the cycle edges $12,13,35,45,67$ meet all seven local degree requirements with \emph{neither} attachment selected.
The count above rules this out and forces both attachments.
Let $\tau\in\{2,3,4,6,7\}$ be the local label of the port $y$ with the gap.
If $\beta_i=0$, the separate cycle through $qf$ is untouched.
Indeed, no three-pair change uses $qf$, and the borrowed mark lies in a cell other than $i$.
The extension of $q$ through $p_{\mathrm{phys}}$ leaves this cycle intact, so the closure fails in this case.

Suppose $\beta_i=1$.
In the pairing description, $F$ is obtained by cutting the three changing pairs and the borrowed mark $\Hmark$.
At a forward three-pair change the gates have yet to be opened, so the work pair on $\Hmark$ is intact.
All other seven-cycles on this mark transmit it in its reference direction by \Cref{lem:step}.
Recall the translation from \Cref{sec:protect},
\[
 (0,1,2,3,4,5)_{\mathrm{cut}}=(p,0,h,2,5,4)_{\mathrm{original}}.
\]
Cut end $0$ leads to $s$.
Cut end $2$ is $h$, which leads to cell end $3$ or coincides with it.

Let $\gamma$ be the value of the current left cell.
Its end $1$ leads back to cut end $0$ along the return path of \Cref{lem:order}.
Tracing \Cref{fig:cells} gives two cases.
\begin{itemize}
\item For $\gamma=0$, cell paths $05,24$ give $14,35$ in the new numbering.
The mark runs from cell end $3$ toward $1$, hence from cut end $2$ toward $0$.
Cutting it gives $26,07$.
\item For $\gamma=1$, cell paths $12,35$ give $03,24$.
The mark runs from cell end $0$ toward $4$, hence from cut end $1$ toward $5$.
Cutting it gives $16,57$.
\end{itemize}
These paths exhaust the exterior by the return-path description in the proof of \Cref{lem:order}.
Thus the only possibilities are
\begin{equation}\label{eq:outside}
  E_0=(07,14,26,35),\qquad E_1=(03,16,24,57).
\end{equation}
For an inverse step, the two adjacent work pairings are the corresponding forward pairings for the new assignment, in reverse order (\Cref{lem:program}).
Cutting the changing pairs leaves the same exterior as in that forward calculation.
The value $\gamma$ may change, but the cut labels and the order of $6,7$ stay fixed.

\paragraph{Why the Five-Cycle Fails}
Consider the cycle $1,2,4,5,3$ with attachments at $1,5$ and wires at $2,3,4$.
The right choice forces $2$--$1$--$3$ and $45$, and the left choice forces $12$ and $3$--$5$--$4$.
But a gap at $4$ forces $2$--$4$--$5$ and $13$, and closure adds $04$.
Without a cut on $\Hmark$, rejoin $67$ in $E_0$.
The path $26,67,70$ gives $20$, so the exterior is $02,14,35$.
Together with $04,25,13$ this gives a single cycle $0253140$.

\paragraph{Checking the Five Gaps}
The failed closure uses edge $24$, which neither normal state uses.
Replacing it by $2$--$6$--$7$--$4$ preserves both states via $67$ and changes the possible closures.

With both attachments selected, cycle vertices $1,5$ lead to ends $1,5$, respectively, in both the forward and inverse steps.
Only $\tau$ needs two cycle edges.
Its neighbors then have degree two, and the four remaining vertices pair consecutively.
Suppress vertex $\tau$.
Closing with $st_y$ pairs the exposed end $\tau$ with $0$.
Call the resulting pairing $Q_\tau$.
For example, in the last panel of \Cref{fig:seven}, suppressing $6$ turns $2$--$6$--$7$ into $27$.
Together with $13,45$ and the closure $06$, this gives $Q_6$.
\Cref{tab:gaps} lists the resulting pairings and a cycle for each exterior in \Cref{eq:outside}.

\begin{center}
\begin{minipage}{\linewidth}
\centering\small
\captionsetup{type=table}
\caption{A proper cycle for every gap in the seven-cycle.
Two digits denote a doubled edge.
The cycle $0726$ alternates $07,26$ from $E_0$ with $72,60$ from $Q_6$.}\label{tab:gaps}
\begin{tabular}{@{}cccc@{}}
\toprule
Gap at $\tau$ & $Q_\tau$ & Cycle in $E_0\mathbin{\uplus}Q_\tau$ & Cycle in $E_1\mathbin{\uplus}Q_\tau$\\
\midrule
$2$ & $02,16,35,47$ & $35$ & $16$\\
$3$ & $03,15,26,47$ & $26$ & $03$\\
$4$ & $04,13,26,57$ & $26$ & $57$\\
$6$ & $06,13,27,45$ & $0726$ & $0316$\\
$7$ & $07,12,35,46$ & $07$ & $0357$\\
\bottomrule
\end{tabular}
\end{minipage}
\end{center}

In each column the cycle misses at least one of the eight ends.
Thus the closure cannot be a single cycle, a contradiction.
\end{proof}

\FloatBarrier

\subsection{Completing the Reduction}\label{sec:paths}

We now read the construction backward, first within one copy and then across both copies.

\begin{proof}[Proof of \Cref{prop:realize}]
Let $P$ be an admissible path.
By \Cref{lem:gaps,lem:exclude} every block is complete, so \Cref{lem:whole} gives a unique bit in each block by \Cref{eq:read}.
If $P$ used $sA_1$, the entire chain would shift and part~\textup{(ii)} of \Cref{lem:test} would give a separate cycle.
Thus $P$ uses the unshifted chain and ends at $z$.
Part~\textup{(i)} gives $\bigoplus_i b_i(x_{-i})=1$, so $x\in\Sol$.

Conversely, for any $x\in\Sol$ select the block choices in \Cref{eq:choice}, all wires, $h_0h_1$ and the edges $A_iB_i$.
By \Cref{lem:test} the result is a Hamiltonian path from $s$ to $z$.
\Cref{lem:whole} forces the internal edges of each block, and the unshifted chain and wires fix all remaining edges.
Thus the two maps are inverse.

Each of the $d$ blocks uses $O(N)$ work pairs and, by \Cref{lem:program}, $O(N)$ changes.
Each pair and each change contributes only a constant number of vertices and edges, giving $O(dN)$ in total.
To generate a list we trace the reference connections with a formal $\Cell_1$ at cell $i$, then maintain a table of partners, updating a constant number of entries per change.
Shared connections and borrowed marks can be ordered by their block and step indices.
These operations and the suppression of fixed paths all take polynomial time.
No step requires finding an assignment to a formula.
The algorithms construct the paths in polynomial time, and \Cref{eq:read} decodes them in a single traversal.
\end{proof}

\begin{proof}[Proof of \Cref{thm:main}]
In \Cref{fig:join}, $t$ has $(q_D-1)+q_D=2q_D-1\ge 7$ neighbors since $q_D\ge4$, and every other vertex has degree three.
Hence $G$ is a simple graph of odd degrees.
Every admissible path uses $h_0h_1$, since otherwise both $h_0$ and $h_1$ would be endpoints in addition to $s$.
In $D_2$, omitting either half of the subdivided edge would similarly force two endpoints besides $s_2$.
Inserting and suppressing the subdivision vertex therefore give inverse maps on admissible paths.

Deleting $t$ from a Hamiltonian cycle leaves a spanning path that crosses $s_1s_2$, the only edge between the copies, exactly once.
Its endpoints were neighbors of $t$ and hence have degree two in their respective copies.
Cutting $s_1s_2$ thus gives two admissible paths.
Conversely, any two such paths determine one Hamiltonian cycle by adding $s_1s_2$ and joining both free ends to $t$.
The labels of the copies determine the order of the paths independently of the direction of traversal.

Together with \Cref{prop:realize,lem:cube} this gives \Cref{eq:main}.
The cycle $C^\star$ corresponds to $(0^n,0^n)$.
Given any other Hamiltonian cycle, split it at $t$ and $s_1s_2$, suppress the extra subdivision vertex, and recover the two strings by \Cref{eq:read}.
The first $n$ bits of each string give the corresponding leaf.
Since the cycle differs from $C^\star$, at least one of these leaves differs from $0^n$. Return any such leaf.
\end{proof}

\paragraph{Prescribing an Edge}
The same completeness result holds if the input also specifies an edge $e\in C^\star$ and the second cycle must contain $e$.
For hardness take $e=s_1s_2$, which belongs to every Hamiltonian cycle of $G$.

For membership, orient $e$ as $xy$ and consider all Hamiltonian paths starting with $xy$.
From a path ending at $v$, choose a neighbor $w$ of $v$ other than $x$ and the predecessor of $v$.
Delete the edge from $w$ to its successor, add $wv$, and reverse the suffix after $w$.
Rotating again at $w$ undoes this move, and distinct choices give distinct new endpoints.
The resulting undirected graph of paths has degree $\deg_G(v)-1-\mathbf 1_{\{vx\in E(G)\}}$ at this path.
Since $\deg_G(v)$ is odd, the odd-degree states are exactly the paths that close to a cycle through $e$.
Each such cycle gives one state, with its orientation fixed by $xy$.

To reduce to \LEAF, use one vertex per incidence of this graph and join the two incidences of each edge.
Encode each incidence uniquely by the ordered path and the position of its rotation vertex $w$.
At each state, pair consecutive incidences in lexicographic order, leaving the last one unpaired if the degree is odd.
Add an edge for each local pair.
Thus the leaves are precisely the unpaired incidences, one for each Hamiltonian cycle through $e$.
All neighbors can be listed in polynomial time, and invalid encodings are isolated.

Let $a\in\{0,1\}^m$ encode the unpaired incidence at the state for $C^\star$.
We compute $a$ in polynomial time by listing the incidences at that state and taking the last one.
To make $0^m$ the starting leaf, relabel all $m$-bit strings by bitwise XOR with $a$.
On input $b$, the new circuit lists $c\oplus a$ for each neighbor $c$ of $b\oplus a$ in the incidence graph.
This relabeling is its own inverse, so any solution $b\ne 0^m$ decodes to an unpaired incidence $b\oplus a\ne a$ and hence to a different Hamiltonian cycle through $e$.

\section{Related Work}\label{sec:related}

\paragraph{Second Hamiltonian Cycles}
Cameron~\cite{Cam01} proved an exponential lower bound on the length of Thomason's walk for cubic graphs constructed by Krawczyk~\cite{Kraw99}.
Further constructions also give long walks~\cite{Zhong18,BS22}.
On cubic bipartite Pfaffian graphs, Bj\"orklund, Kaski, and Nederlof~\cite{BKN24} showed that the walk takes only linearly many steps.
They also gave a linear-time algorithm for finding three other Hamiltonian cycles through a prescribed cycle edge in bipartite Pfaffian graphs of minimum degree at least three.
For general cubic graphs, Deligkas et al.~\cite{DMSZ20} gave a deterministic exponential-time algorithm using linear space.

\paragraph{Long Cycles}
Thomassen~\cite{Thomassen98} and Haxell, Seamone, and Verstraete~\cite{HSV07} used independent dominating sets to prove multiplicity results for regular graphs.
One can also relax the requirement that the second cycle span the graph~\cite{BST99,DMSZ24}.
Gir\~ao, Kittipassorn, and Narayanan~\cite{GKN19} proved that minimum degree three guarantees a second cycle of length $n-o(n)$ in an $n$-vertex Hamiltonian graph.

\paragraph{Encoding Parity}
The study of total search relates computational complexity to the principles that guarantee existence~\cite{MP91,Pap94,GP18}.
Cameron and Edmonds~\cite{CE99} proved graph-theoretic existence results by applying the handshaking lemma to auxiliary graphs.
Our reduction goes in the opposite direction, realizing the leaves of a succinct auxiliary graph as spanning paths in an explicit graph.
Our cube construction draws on Chen and Deng's embedding of a directed path problem in a planar coloring~\cite{CD09}.
Counting modulo two allows our routes to overlap.
Belovs et al.~\cite{BIQSY17} encode leaves as satisfying assignments of an arithmetic circuit.
For \SMITH\ we need polynomial-size formulas with the additional property that formula $i$ never reads bit $i$.

\paragraph{Examples in \PPA}
Among the geometric problems complete for \PPA\ are variants of Sperner's lemma~\cite{Grigni01,Deng16} and two-dimensional Tucker~\cite{ABB20}.
Filos-Ratsikas and Goldberg proved \PPA-completeness for consensus halving~\cite{FG18}, necklace splitting, and the discrete ham sandwich problem~\cite{FG19}.
For several of these problems, hardness persists under constant approximation~\cite{DFHM22}.
Haviv~\cite{Haviv21} proved \PPA-completeness for finding a fair independent set in a cycle whose vertices are partitioned into groups.
In that problem the partition encodes the instance.
In \SMITH\ the edges outside the given cycle play this role.

\section{Conclusion}\label{sec:conclusion}

The same row of cells both recognizes the leaves and forces a common endpoint for all admissible paths.
In the intended traversal the row tests the parity of all formulas.
A shift at block $i$ lets us isolate formula $b_i$.
Since $b_i$ ignores $x_i$, the single-cycle test gives the same answer at both ends of the list.
Preserving this test at each intermediate step rules out ordinary gaps, and the marked path through the seven-cycle rules out the remaining gaps.
As a result, every Hamiltonian cycle enters and leaves the exceptional vertex $t$ along the same two edges.
All the choices that encode a pair of leaves occur inside the two copies.

A common edge also constrains the number of Hamiltonian cycles.
By Thomason's theorem~\cite{Thomason78}, this number must be even.
Exactly two Hamiltonian cycles are impossible in any graph of odd degrees, since an edge in their symmetric difference would lie on just one.
For an instance with two leaves, four cycles are therefore optimal among constructions with a common cycle edge.
Our construction achieves this count at the cost of a vertex $t$ of unbounded degree.
Whether \SMITH\ is \PPA-complete for cubic graphs remains open.

\section*{AI Disclosure}
OpenAI's ChatGPT assisted with the development of the reduction, the exploration of alternative constructions, and computational checks on small instances.
It also assisted with the literature search, the drafting and revision of the manuscript, and the preparation of the figures and \LaTeX\ source.

\printbibliography
\clearpage
\appendix
\section{Tracing the Reduction on a One-Bit Instance}\label{app:example}

In our \LEAF\ instance, the circuit lists $v\bitnor v$ as the sole neighbor of $v\in\{0,1\}$.
We trace \Cref{alg:reduce} from this single edge to the four Hamiltonian cycles of $G$.

\subsection{From One Edge to Six Cells}\label{app:cube}

\paragraph{Tracing the Cube Edges}
The lists are reciprocal, so one NOR gate suffices.
Thus $R(0)=01$, $R(1)=10$, $d=3\cdot2=6$ and $B_e=0110$ for $e=\{0,1\}$.
The starting leaf $0$ therefore has cube name $x^\star=010000$.
Both routes write $0110$, then erase the first two bits and meet at $000110$ (\Cref{lem:cube}).
Write $\beta(x)=(b_1(x_{-1}),\ldots,b_6(x_{-6}))$ for the six edge indicators.

\begin{figure}[!htb]
\centering
\begin{tikzpicture}[x=2.13cm,y=.94cm,font=\small]
\foreach \j/\code/\bits in {0/010000/000100,1/010100/000110,2/010110/010010,3/000110/110000,4/100110/100010,5/100100/000110,6/100000/000100}{
  \node[box,inner sep=3pt] (x\j) at (\j,0) {$\code$};
  \node[ink] at (\j,-.68) {$\bits$};}
\foreach \j/\k/\coord in {0/1/4,1/2/5,2/3/2,6/5/4,5/4/5,4/3/1}{
  \draw[route,-{Stealth[length=1.6mm]}] (x\j) -- node[above,font=\footnotesize] {$\coord$} (x\k);}
\node[anchor=east] at (-.51,0) {$x$};
\node[anchor=east] at (-.51,-.68) {$\beta(x)$};
\node[sea] at (0,.58) {Leaf $0$};
\node[sea] at (6,.58) {Leaf $1$};
\node[steel] at (3,.58) {Meeting point};
\end{tikzpicture}
\caption{Each arrow is labeled by the coordinate it flips.
The ones in $\beta(x)$ record the labels incident to $x$, regardless of direction.
Only the two leaf names have odd parity.}\label{fig:example-cube}
\end{figure}
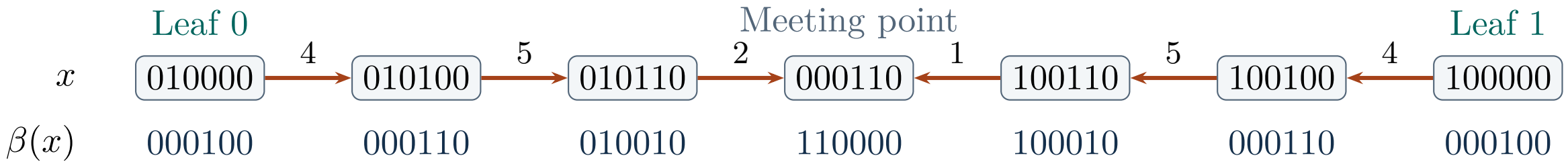

\paragraph{Reading Off the Formulas}
Deleting bit $2$ from either end of the unique edge labeled $2$ gives $00110$, the string tested by $b_2$.
The two edges labeled $4$ require $x_1\ne x_2$ and $x_3=x_5=x_6=0$.
Reading \Cref{fig:example-cube} with $\bar a=\neg a$ and $\delta=x_1\oplus x_2$ gives
\[
\begin{aligned}
 b_1&=\bar x_2\land\bar x_3\land x_4\land x_5\land\bar x_6,
 &b_4&=\delta\land\bar x_3\land\bar x_5\land\bar x_6,\\
 b_2&=\bar x_1\land\bar x_3\land x_4\land x_5\land\bar x_6,
 &b_5&=\delta\land\bar x_3\land x_4\land\bar x_6,\\
 b_3&=0, &b_6&=0.
\end{aligned}
\]
Every vertex outside the figure has $\beta(x)=000000$.
Thus $\Sol=\{010000,100000\}$.

\paragraph{The Unshifted Row}
At either leaf name, $\beta(x)=000100$.
With $45$ added in every cell, only cell $4$ crosses the tracks, so $h_0h_1$ joins them into one spanning path.
The two paths differ inside blocks $1$ and $2$ even though their six cell values agree.

\paragraph{The Shift at Block 2}
To test block $2$, take the ends of the cube edge labeled $2$.
\[
 x=000110,\qquad \beta(x)=110000,
 \qquad x'=010110,\qquad \beta(x')=010010.
\]
Both have even parity.
Flipping $x_2$ exchanges the values of cells $1$ and $5$ while $b_2$ stays one.
In $E^{(2)}$ we replace $B_2p_2$ by $sp_2$ and select the chain edges
\[
 A_1B_1,\quad A_2B_2,\quad B_2A_3,\quad B_3A_4,\quad B_4A_5,\quad B_5A_6,\quad B_6z .
\]
The path through $z$ joins $2$ to $5$ in cell $6$.
This gives $04,13$ for either cell value, so $04$ supplies the same join $25$ one cell to the left.
Repeating down to cell $3$ gives a path from its end $0$ to its end $4$.
From end $2$ of cell $2$ we follow that path and return via $A_3,B_2,A_2$ to end $4$ of cell $2$.
This join $24$ turns $04,12,35$ into $01,35$, giving one cycle for both assignments by \Cref{lem:test}.

\paragraph{Entering Cell 1}
Write $p=p_2$, $q=q_2$, and let $e_{j,k}$ denote end $k$ of cell $j$.
In \Cref{ln:enter} of \Cref{alg:list}, replace $pq,ff'$ by $pf',qf$ at the mark $\Gmark$ of cell $2$.
Since $b_2=1$, the path from $q$ meets $f'$ first, so this change reverses a segment of the cycle.
In the first row of \Cref{tab:entry}, take $(L,R)=(e_{1,0},e_{1,1})$, $c=e_{3,1}$, $e=e_{6,3}$ and let $r$ be the end nearer $s$ of the work pair between $s$ and cell $1$.
Targeting $L$ at position $4$ takes $pc\,|\,eR\,|\,Lr$ to $pL\,|\,Re\,|\,cr$.

\subsection{Following the Changes in Block 2}\label{app:block}

The two entry steps start $T$ in the list $TJT^{-1}$ of \Cref{alg:list}.
We arrange and open every cell except cell $2$, write $x_2$ with $J$, and restore the row with $T^{-1}$.

\paragraph{The First Seven-Cycle}
Use bare digits for ends of cell $1$.
Via $04,12$ in cell $2$, the exterior path $23$ of cell $1$ runs through the suffix from $h=e_{3,4}$ to $t'=e_{3,0}$.
With this path compressed to $23$, the traversal words are $p045321w$ at $x$ and $p054231w$ at $x'$, where $w=e_{6,3}$.
Among these eight ends only target $1$ has a positive even position in both words.
After reversing to $1$, the only common target is $0$, which undoes the change.
We therefore change three pairs at once, cutting only $2h$ on the path $23$.
\[
  (p0,2h,45)\quad\longrightarrow\quad (p4,0h,25).
\]
In \Cref{fig:seven}, the cut labels $0,\ldots,5$ stand for $(p,0,h,2,5,4)$ in that order.
Thus $01,23,45$ become $05,12,34$, with $67$ carrying the mark $\Hmark$ of cell $1$.
In cell labels, the insertion $h\cdots t'$ now lies in $03$.
For either cell value we traverse it from $h$ to $t'$, so the same three targets move it to the front.
\[
 p4\,|\,0h\,|\,t'3
 \ \xrightarrow{0}\ p0\,|\,4h\,|\,t'3
 \ \xrightarrow{t'}\ pt'\,|\,h4\,|\,03
 \ \xrightarrow{h}\ ph\,|\,t'4\,|\,03 .
\]
The target positions are $2,4,2$ (\Cref{lem:flip}), and cell $1$ now has both joins $25,03$.

\paragraph{Arranging the Right Part}
Set $a=t'$, $b=h$ and $K=e_{1,4}$.
Together with $Re,cr$ from the entry step, the last word gives $pb\,|\,aK\,|\,Re\,|\,cr$.
The branch starting at \Cref{ln:bridge} targets $R,c,a,b$ at positions $4,6,4,2$, giving $pb\,|\,ae\,|\,cK\,|\,Rr$.
Thus $p$ enters cell $3$ at $4$, and the return from $c$ passes through cell $1$.

For $j=3,4,5$, write bare digits for ends of cell $j$ and $(a',b',c')=(e_{j+1,0},e_{j+1,4},e_{j+1,1})$.
By \Cref{tab:right}, targeting $0,5,a',4$ installs $25$ and inserts the suffix into $03$.
For cell $5$ the positions are $6,2,4,6$ at $x$ and $2,6,8,4$ at $x'$.
The next targets $0,c',b'$ repeat the move above with $(h,t')=(b',c')$, leaving $03$ and pairing $p$ with $b'$.
Cell $6$ already has $25,03$ when the loop ends.
Each new cell goes first, so we open cells $6,5,4,3,1$ in that order, each from $4$ to $1$.

\paragraph{Opening the Gates}
In cell $1$, switch to output-gate labels.
The joins $25,03$ become $3b,a8$, and $0,1$ now denote $p$ and its partner.
Both copies give one at $x$, so we start from $014267a8c9b35d$ in \Cref{tab:top}.
Target $c$ reverses positions $1$ through $8$, giving $0c8a762419b35d$.
Targets $5,9,a,3,4,1$ at positions $12,4,10,8,4,2$ restore $01\,|\,45\,|\,32\,|\,67\,|\,ab\,|\,98\,|\,cd$.

The first copy's restored marks $23,45$ become its root's marks $(7,6),(a,5)$ in local NOR labels.
Follow the leftmost branch of $b_1$ in \Cref{app:check}, expanding $u\land v$ as $\bar u\bitnor\bar v$.
At $x$ the successive gates have inputs $00,11,00,11,00$.
Use $2,a,3,5,8,1$ at each gate, renaming $23,45$ as above before descending to its left child.
At the last gate $x_2\bitnor x_2$ these targets take $0129a567843b$ to $0123456789ab$ by \Cref{tab:nor}, exposing both readings from head to tail.

\paragraph{Writing and Restoring}
For each reading of $x_2$, the targets $a',a,b',\ell,u'$ occur at positions $4,2,6,4,2$ and restore the partner $u'$ of $p$.
\[
  pu'\,|\,\ell a\,|\,a'b\,|\,b'r
   \quad\longrightarrow\quad
  pu'\,|\,\ell b\,|\,b'a'\,|\,ar .
\]
Since $T$ acts only on work pairs, writing the new readings gives exactly the state reached by opening at $x'$.
Thus $T^{-1}$ restores cell $1$ using row $00$ of \Cref{tab:top}, although we opened it using row $11$.

\subsection{Checking the Graph and Decoding a Second Cycle}\label{app:check}

\paragraph{Checking a Gap in Both Directions}
The change at cell $1$ and its inverse use distinct seven-cycles on the same mark $\Hmark$.
To recover the exteriors in \Cref{eq:outside}, use the cut labels of \Cref{app:block}.
Cell end $1$ leads back to cut end $0$ and cell end $3$ leads to cut end $2$ through $h$.
In both steps $\Hmark$ runs from cut end $6$ to cut end $7$ (\Cref{fig:cells,fig:seven}).
\begin{itemize}
\item At $x$, cell $1$ has value one.
Its paths $12,35$ give $03,24$ in cut labels.
The marked path $04$ runs from cut end $1$ to $5$, so cutting it adds $16,57$ to give $E_1$.
\item At $x'$, cell $1$ has value zero.
Its paths $05,24$ give $14,35$.
The marked path from $3$ to $1$ runs from cut end $2$ to $0$, so cutting it adds $26,07$ to give $E_0$.
\end{itemize}
Now omit the half-wire incident to seven-cycle vertex $4$ (cell end $5$).
The proof of \Cref{lem:exclude} forces both attachments, and vertex $4$ needs both incident cycle edges.
On the ring $1,2,6,7,4,5,3$ this forces $7$--$4$--$5$, leaving $13,26$.
Closing adds $04$, so $Q_4=(04,13,26,57)$.
It shares $57$ with $E_1$ and $26$ with $E_0$, closing a separate cycle in either direction.
With the five-cycle, the same gap on the return trip would give a single cycle $0253140$ (\Cref{sec:exclude}).

\paragraph{Fixing the Formula Trees}
For the exact counts below, expand each occurrence separately using $\bar a=a\bitnor a$, $a\land b=\bar a\bitnor\bar b$, and $a\oplus b=(a\bitnor b)\bitnor(a\land b)$.
We use the trees
\[
\begin{aligned}
 F(y)&=(\bar y\land\bar x_3)\land\bigl(x_4\land(x_5\land\bar x_6)\bigr),\\
 b_1&=F(x_2),\quad b_2=F(x_1),\quad b_3=b_6=x_1\bitnor\bar x_1,\\
 b_4&=\delta\land\bigl(x_3\bitnor\overline{x_5\bitnor x_6}\bigr),\qquad
 b_5=\delta\land\bigl(x_4\land(x_3\bitnor x_6)\bigr).
\end{aligned}
\]
The six trees have $43,43,2,21,23,2$ NOR gates before duplication.
Across both formula copies, $x_2$ has $2(8+6+6)=40$ readings in cells $1,4,5$.
For block $2$, entry, cell $1$, the transition to cell $3$ and the right loop take $2+4+4+3\cdot7=31$ changes.
The five cells to open have $43+2+21+23+2=91$ NOR gates per copy.
Including the five output gates gives $|T|=31+5\cdot7+2\cdot91\cdot6=1{,}158$.
Hence $m_2=2|T|+5\cdot40=2{,}516$.

\begin{table}[!htb]
\centering\small
\caption{The length $m_i$ and seven-cycle count $k_i$ include both $T$ and $T^{-1}$ in \Cref{alg:list}.}\label{tab:example-counts}
\begin{tabular}{@{}lrrrrrr@{}}
\toprule
Block $i$ & 1 & 2 & 3 & 4 & 5 & 6\\
\midrule
Readings of $x_i$ & 52 & 40 & 44 & 24 & 40 & 80\\
Opening length & 1,157 & 1,158 & 1,647 & 1,416 & 1,389 & 1,638\\
$m_i$ & 2,574 & 2,516 & 3,514 & 2,952 & 2,978 & 3,676\\
$k_i$ & 0 & 2 & 4 & 6 & 8 & 10\\
\bottomrule
\end{tabular}
\end{table}

\paragraph{Assembling the Graph}
Each block contributes $2m_i+6+6k_i$ vertices, of which $2m_i+6+4k_i$ are ports.
Adding the $16$ vertices of the chain and $h_0h_1$ gives $36{,}652$ vertices and $36{,}592$ ports by \Cref{tab:example-counts}.
All but six of the $36{,}592/2$ wires are subdivided, so $D$ has $54{,}942$ vertices.
The two copies, one extra subdivision and $t$ give $109{,}886$ vertices in $G$.

\paragraph{Decoding}
Write $P_0,P_1$ for the paths of $010000,100000$.
The given cycle uses $P_0$ twice.
Join $P_0$ in $D_1$ to $P_1$ in $D_2$, using both halves of the subdivided edge.
Cutting at $t$ and $s_1s_2$ reveals $p\alpha$ only in block $2$ of $D_1$ and block $1$ of $D_2$.
Thus \Cref{eq:read} recovers $010000,100000$, whose first bits give $(0,1)$.
The other two cycles encode $(1,0)$ and $(1,1)$, so every second cycle yields leaf $1$.
\end{document}